\documentclass[fleqn,usenatbib]{mnras}

\usepackage{newtxtext,newtxmath}
\usepackage[T1]{fontenc}
\usepackage{graphicx}
\usepackage{amsmath}
\usepackage{xcolor}

\newcommand{\Msun}{\ensuremath{\mathrm{M}_\odot}}
\newcommand{\Rsun}{\ensuremath{\mathrm{R}_\odot}}
\newcommand{\Lsun}{\ensuremath{\mathrm{L}_\odot}}
\newcommand{\Mwd}{M_\mathrm{WD}}
\newcommand{\Mrg}{M_\mathrm{RG}}
\newcommand{\porb}{P_\mathrm{orb}}
\newcommand{\Krg}{K_\mathrm{RG}}
\newcommand{\kms}{\ensuremath{\mathrm{km\,s}^{-1}}}

\newcommand{\Gaia}{\textit{Gaia}}
\newcommand{\fhot}{\ensuremath{f_{\rm hot}}}
\newcommand{\ebv}{\ensuremath{E(B-V)}}

\title[T CrB as seen by \textit{Gaia}]{The orbit of the recurrent nova T Coronae Borealis as seen by \textit{Gaia} and analysed with \emph{Claude}}

\author[C. Knigge et al.]{
Christian Knigge,$^{1}$\thanks{E-mail: c.knigge@soton.ac.uk}
Poshak Gandhi,$^{1}$
Yue Zhao,$^{1}$
Pornisara Nuchvanichakul$^{1}$
and Simone Scaringi$^{2,3}$
\\
$^{1}$School of Physics and Astronomy, University of Southampton, Highfield, Southampton SO17 1BJ, UK\\
$^{2}$Centre for Extragalactic Astronomy, Department of Physics, Durham University, South Road, Durham DH1 3LE, UK\\
$^{3}$INAF-Capodimonte Astronomical Observatory, Salita Moiariello 16, 80131 Naples, Italy\\
}

\date{Accepted XXX. Received YYY; in original form ZZZ}
\pubyear{2026}

\pdfglyphtounicode{u1D434}{0041}
\pdfglyphtounicode{u1D435}{0042}
\pdfglyphtounicode{u1D438}{0045}
\pdfglyphtounicode{u1D439}{0046}
\pdfglyphtounicode{u1D43A}{0047}
\pdfglyphtounicode{u1D43C}{0049}
\pdfglyphtounicode{u1D43E}{004B}
\pdfglyphtounicode{u1D43F}{004C}
\pdfglyphtounicode{u1D440}{004D}
\pdfglyphtounicode{u1D441}{004E}
\pdfglyphtounicode{u1D443}{0050}
\pdfglyphtounicode{u1D445}{0052}
\pdfglyphtounicode{u1D447}{0054}
\pdfglyphtounicode{u1D449}{0056}
\pdfglyphtounicode{u1D44B}{0058}
\pdfglyphtounicode{u1D44C}{0059}
\pdfglyphtounicode{u1D44D}{005A}
\pdfglyphtounicode{u1D44E}{0061}
\pdfglyphtounicode{u1D44F}{0062}
\pdfglyphtounicode{u1D450}{0063}
\pdfglyphtounicode{u1D451}{0064}
\pdfglyphtounicode{u1D452}{0065}
\pdfglyphtounicode{u1D453}{0066}
\pdfglyphtounicode{u1D454}{0067}
\pdfglyphtounicode{u1D456}{0069}
\pdfglyphtounicode{u1D457}{006A}
\pdfglyphtounicode{u1D458}{006B}
\pdfglyphtounicode{u1D45A}{006D}
\pdfglyphtounicode{u1D45C}{006F}
\pdfglyphtounicode{u1D45D}{0070}
\pdfglyphtounicode{u1D45E}{0071}
\pdfglyphtounicode{u1D45F}{0072}
\pdfglyphtounicode{u1D460}{0073}
\pdfglyphtounicode{u1D461}{0074}
\pdfglyphtounicode{u1D463}{0076}
\pdfglyphtounicode{u1D464}{0077}
\pdfglyphtounicode{u1D465}{0078}
\pdfglyphtounicode{u1D6FC}{03B1}
\pdfglyphtounicode{u1D6FD}{03B2}
\pdfglyphtounicode{u1D6FE}{03B3}
\pdfglyphtounicode{u1D6FF}{03B4}
\pdfglyphtounicode{u1D706}{03BB}
\pdfglyphtounicode{u1D707}{03BC}
\pdfglyphtounicode{u1D708}{03BD}
\pdfglyphtounicode{u1D70B}{03C0}
\pdfglyphtounicode{u1D70C}{03C1}
\pdfglyphtounicode{u1D70E}{03C3}
\pdfglyphtounicode{u1D70F}{03C4}
\pdfglyphtounicode{u1D712}{03C7}
\pdfglyphtounicode{u1D713}{03C8}
\pdfglyphtounicode{u1D714}{03C9}
\pdfglyphtounicode{u1D71B}{03C0}
\begin{document}
\label{firstpage}
\pagerange{\pageref{firstpage}--\pageref{lastpage}}
\maketitle

\begin{abstract}
T Coronae Borealis, a symbiotic recurrent nova expected to erupt soon, contains a massive white dwarf (WD)
accreting from a red giant (RG) in a $\porb \simeq 227.6$~d orbit. Its component masses, and hence whether the WD
is growing towards the Chandrasekhar limit, hinge on a poorly known inclination. We use
\Gaia\ Data Release~4 (DR4) to measure the orbit directly. The DR4 epoch radial velocities give
$\Krg = 24.21 \pm 0.09$~\kms, consistent with ground-based values. The epoch astrometry clearly reveals the
photocentre orbit. Measuring it accurately requires modelling two systematic effects that the pipeline
leaves uncorrected: a chromatic error, predicted from the epoch BP/RP spectra, and a slow drift between \Gaia's two
fields of view. The joint
fit yields $i = 66.0 \pm 1.7^\circ$, a photocentre semi-major axis $\alpha = 0.468 \pm 0.018$~mas and a
zero-point-corrected parallax $\varpi = 1.100 \pm 0.016$~mas ($d = 909 \pm 13$~pc). This is $2.9\sigma$ below
the DR4 catalogue value, which is biased by its single-star solution. The epoch BP/RP and RVS spectra show that the hot
component contributed $21 \pm 2$ per cent of $G$-band light, for $\ebv = 0.10 \pm 0.02$
from the 2175~\AA\ feature in \textit{HST} spectra. At our inclination, a WD near the Chandrasekhar
mass requires a giant of $\Mrg \simeq 1.05~\Msun$, whereas the latest dynamical giant mass
implies $\Mwd \simeq 1.13~\Msun$. The photocentre orbit's size, and its response to the changing
hot-light fraction, place the hot light near the centre of mass rather than on the WD.
We briefly discuss the implications of human-directed, AI-driven research, of which this paper is an example.
We release the data, code and a prompt-level transcript of the work.
\end{abstract}


\section{Introduction}
\label{sec:intro}

Recurrent novae are accreting white dwarfs (WDs) that have been seen to undergo more than one thermonuclear nova eruption. 
Short recurrence times require high WD masses and high accretion rates, since only then can the critical envelope mass
for ignition be reached within decades rather than millennia. This makes recurrent novae prime candidates for
the single-degenerate channel of Type Ia supernovae (SNe~Ia): \emph{if} the WD retains more mass between eruptions
than it ejects in them, it must eventually approach the Chandrasekhar limit.

T Coronae Borealis (T CrB) is the best-known member of this class. It erupted in 1866 and 1946 (Fig.~\ref{fig:lightcurve}a), and very likely
also in 1787 and 1217 \citep{Schaefer2023b}. It is a symbiotic system, in which an M-type red giant (RG) transfers mass to the WD
in a circular orbit with $\porb \simeq 227.6$~d. Since 2015, T CrB has been in a ``super-active'' state with
greatly enhanced accretion. This is very similar to the high state seen before the 1946 eruption, and it was
followed by a pre-eruption dip in 2023 \citep{Munari2025,Schaefer2025}. The next eruption is therefore widely expected in the
next few years.

The key parameters of the system have proved surprisingly hard to pin down. The giant's radial-velocity (RV) orbit
is exquisitely well determined from decades of spectroscopy \citep[e.g.][]{Fekel2000,Planquart2025,Hinkle2025}, but
an RV curve only constrains $\Mwd\sin^3 i$, where $i$ is the orbital inclination, and similar combinations. All existing estimates of the component
masses therefore rely on indirect inferences of the inclination. \citet{Belczynski1998} combined the ellipsoidal
amplitude with evolutionary constraints to find $i = 60 \pm 5^\circ$ and $\Mwd = 1.2 \pm 0.2~\Msun$.
\citet{Stanishev2004} adopted $i \simeq 67^\circ$ by \emph{requiring} $\Mwd = 1.37~\Msun$, the value that
\citet{Hachisu2001} derived by modelling the outburst light curve. Most recently,
\citet{Hinkle2025} carried out a joint analysis of the RVs, near-infrared ellipsoidal light curves, the spectral
energy distribution, the rotational velocity and the interferometric angular diameter. They found
$i = 55.1^{+0.7}_{-0.6}$~deg, $\Mwd = 1.37 \pm 0.01~\Msun$ and $\Mrg = 0.69^{+0.02}_{-0.01}~\Msun$. However, this
solution assumes a synchronously rotating giant (which the fit then finds to fill its Roche lobe), fixes the distance to the \Gaia\ DR3 value and
imposes $\Mwd \le 1.38~\Msun$ as a prior. It also predicts $v\sin i = 11.6~\kms$, whereas they measure
$8.7 \pm 0.4~\kms$, and \citet{Munari2025} find only $4.75 \pm 0.26~\kms$. When the parallax is left free, the
inclination drops to $50 \pm 1^\circ$. Not surprisingly, the question of whether T CrB is a viable SN~Ia progenitor
remains open. \citet{Schaefer2025} argues from the orbital period change across the 1946 eruption that the WD
loses far more mass than it accretes, while hydrodynamical models predict net growth \citep{Starrfield2025}.

Against this background, \Gaia\ DR4 offers something genuinely new: epoch astrometry, epoch RVs and epoch
low-resolution spectroscopy covering 5.5~yr, all obtained during the super-active state. Since the giant dominates
the optical light, the photocentre of T CrB should trace a scaled-down version of the giant's orbit on the sky. The
shape of this orbit gives the inclination directly, without any assumptions about the giant's structure or
rotation. Its size, combined with the parallax and the RV orbit, constrains how much light comes from the hot
component (the accreting WD, its accretion disc and the ionized gas around them; we refer to its light as ``hot
light'' for short) -- and, as we shall see, \emph{where} that light comes from.

The purpose of this paper is to extract and jointly analyse this wealth of information. In Section~\ref{sec:data}, we describe the \Gaia\
DR4 data. In Section~\ref{sec:rv}, we derive the spectroscopic orbit from \Gaia's own RVs. In
Section~\ref{sec:astrometry}, we fit the astrometric orbit jointly with the RVs and show that two systematic effects
must be modelled to obtain reliable results. In Section~\ref{sec:uv}, we measure the interstellar reddening from
archival \textit{HST} spectra. In Section~\ref{sec:xp}, we use this to decompose the DR4 epoch BP/RP spectra into
giant and hot-component light. In Section~\ref{sec:combined}, we combine all of these results to constrain the
component masses and the location of the hot light. We discuss our findings in Section~\ref{sec:discussion} and
summarize our conclusions in Section~\ref{sec:conclusions}. The analysis was carried out, and the first draft of
this paper written, largely by an AI model, Claude (Anthropic), directed and checked by the human authors; we describe how,
and what we think this implies, in a note at the end of the paper.

\section{\textit{Gaia} DR4 Data}
\label{sec:data}

\begin{figure*}
  \includegraphics[width=\textwidth]{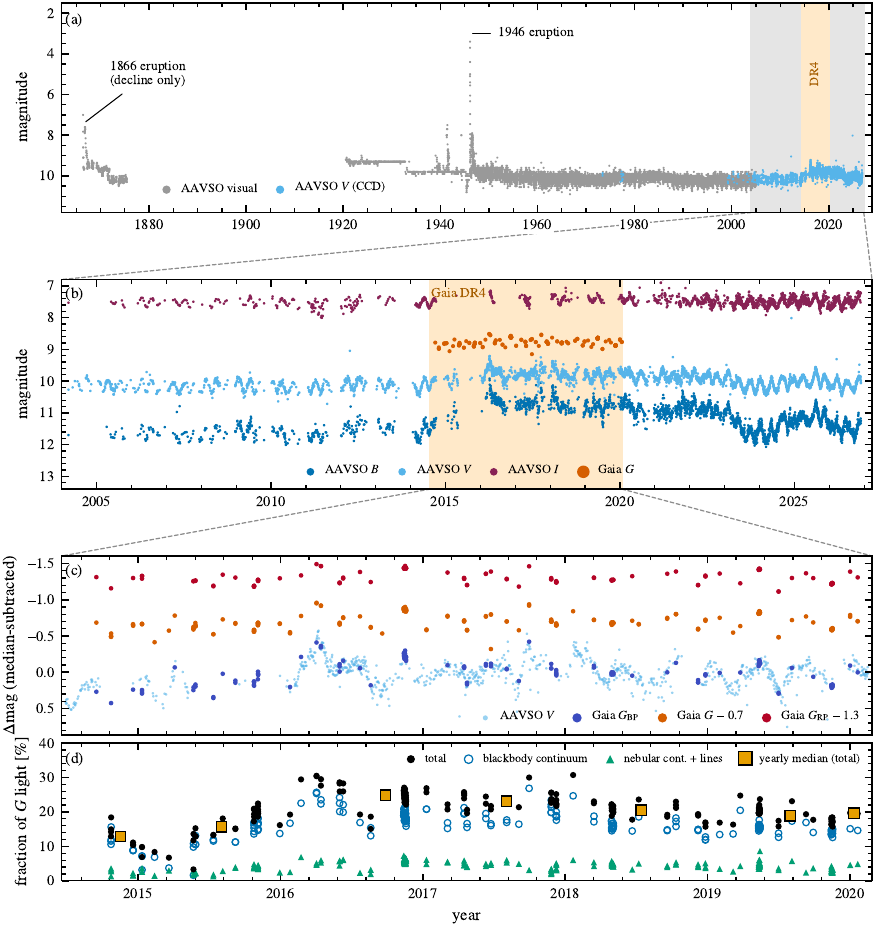}
  \caption{The optical behaviour of T CrB. \textbf{(a)} The full AAVSO record: nightly medians of visual estimates
  (grey; before 2005, with isolated discrepant nights removed) and CCD $V$ (blue). The AAVSO record of the 1866
  eruption starts after its peak. The grey band marks the range of panel (b), and the dashed lines connect each
  zoomed range to the panel below it. \textbf{(b)} 2004--2026: AAVSO CCD $B$, $V$ and $I$ nightly medians and \Gaia\ epoch
  $G$ magnitudes. A few observers' $I$-band data are offset by 0.4--1.2~mag, with no counterpart in their own $V$; we
  omit observer-nights whose $V - I$ differs by more than 0.35~mag from that of the other observers. We do not use
  ASAS-SN photometry \citep{Shappee2014,Kochanek2017}, since T CrB is close to its saturation limit. The DR4 interval
  is shaded; the super-active state began in 2015 and was followed by the 2023 dip. \textbf{(c)} The DR4 interval,
  showing \Gaia\ epoch $G_{\rm BP}$, $G$ and $G_{\rm RP}$ relative to their medians (offset as labelled), with AAVSO $V$
  aligned to $G_{\rm BP}$. The $\simeq$114-d ellipsoidal modulation is superposed on the slower evolution of the
  super-active state. \textbf{(d)} The fraction of the $G$-band light contributed by the hot component, from the
  forward-modelled decomposition of the epoch XP spectra (Section~\ref{sec:xp}): total (black dots), blackbody
  continuum (open blue circles) and nebular continuum plus emission lines (green triangles), with yearly medians of
  the total (orange squares). Note that the hot-light fraction peaks in 2016, coincident with the brightest phase of
  the super-active state.}

  \label{fig:lightcurve}
\end{figure*}

T CrB (\Gaia\ source\_id=1220110705972528512, with a G-band magnitude $G \simeq 8.8$) has a full set of DR4 epoch data. We use
(i) 230 epoch-astrometry transits, of which 202 pass our selection (Section~\ref{sec:astrometry}), spanning
2015.0--2020.0; (ii) 89 epoch RVS radial velocities (87 flagged as valid, 2014.8--2020.0) and the corresponding
epoch RVS spectra; (iii) 227 epoch BP/RP (XP) spectra, of which 198 are used (Section~\ref{sec:xp}); and (iv) the
epoch $G$, $G_{\rm BP}$ and $G_{\rm RP}$ photometry. All of these were obtained during the super-active state (Fig.~\ref{fig:lightcurve}b). Perhaps surprisingly,
the DR4 catalogue itself contains no binary solution for T CrB: it is absent from all 15 non-single-star tables,
from the spectroscopic orbit table and from the variability-induced-mover table, and it has a single-star
astrometric solution with RUWE $= 1.85$. The closest the catalogue gets to an orbit is the long-period-variable
model of the RVs, whose dominant term (period $227.68 \pm 0.38$~d, amplitude $23.87 \pm 0.09$~\kms) is effectively a
sinusoidal RV curve. Appendix~\ref{app:catalogue} lists the full content of DR4 for T CrB. For comparison with
the \Gaia\ RVs, we also use the compilation of 206 RVs (1946--2024) by \citet{Hinkle2025}. It includes their own new
velocities and the data of \citet{Sanford1949}, \citet{Kraft1958}, \citet{Kenyon1986}, \citet{Fekel2000} and \citet{Planquart2025}.

\section{The Spectroscopic Orbit from \textit{Gaia} Alone}
\label{sec:rv}

\begin{figure}
  \includegraphics[width=\columnwidth]{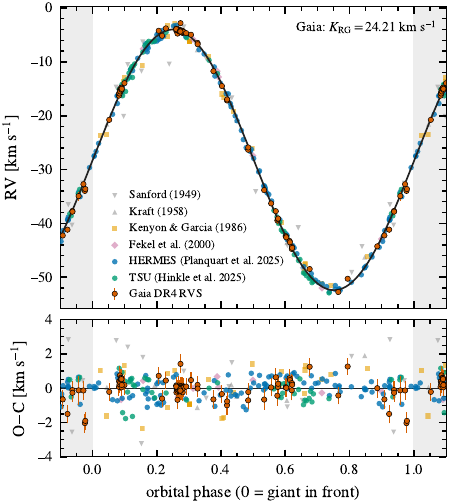}
  \caption{Radial velocities of the M giant, folded on $\porb = 227.5494$~d with phase zero at inferior conjunction of the
  giant, i.e.\ with the giant in front of the WD (Table~\ref{tab:params}; see footnote~\ref{fn:tconj}). Orange circles are the \Gaia\ DR4 epoch RVS velocities, with error bars that include the
  fitted jitter. The other symbols show the literature compilation of \citet{Hinkle2025}, colour-coded by source.
  Each literature set has been shifted by its mean offset from the \Gaia-only orbit (solid line; $+0.1$ to
  $+0.4$~\kms). Shaded regions repeat the phase range. \textbf{Bottom:} residuals.}
  \label{fig:rv}
\end{figure}

The DR4 epoch RVs of T CrB are of remarkably high quality. Their formal errors are $\simeq 0.25$~\kms, and a
circular-orbit fit requires only an additional jitter of $s_\mathrm{RV} = 0.48 \pm 0.05$~\kms, which is entirely typical
of M giants. Fitting the \Gaia\ RVs alone, we find $\Krg = 24.21 \pm 0.09$~\kms\ and
$\gamma = -28.20 \pm 0.07$~\kms. This compares well with $\Krg = 24.086 \pm 0.060$~\kms\ from the 206 RVs compiled
by \citet{Hinkle2025}. Fig.~\ref{fig:rv} shows that the \Gaia\ RVs follow the century-long literature RV curve
remarkably closely. Each literature data set differs from the \Gaia\ curve only by a small zero-point offset
($+0.1$ to $+0.4$~\kms).

The 5.5-yr baseline of the \Gaia\ RVs is too short to compete with the literature on the period. A free fit gives
$\porb = 227.33 \pm 0.06$~d, compared with $227.549 \pm 0.005$~d from the full baseline \citep{Hinkle2025}. However,
this is \emph{not} a \Gaia-specific problem: the HERMES RVs taken during the same interval give an equally short
$227.45 \pm 0.08$~d. In our view, the likeliest explanation is correlated (pulsational) jitter over a short window.
We therefore fix $\porb = 227.5494$~d in all subsequent fits. With this period, the \Gaia\ RV phase agrees with the
\citet{Hinkle2025} ephemeris to within $0.00 \pm 0.14$~d.\footnote{\citet{Hinkle2025} describe their epoch
$T_{\rm conj} = 2455029.0$ as a conjunction with the giant in front of the WD. However, in their RV model,
$v = \gamma - K\sin[2\pi(t - T_{\rm conj})/\porb]$, the giant's velocity decreases through $\gamma$ at $T_{\rm conj}$, so
the giant is then at its farthest point, \emph{behind} the WD. Throughout this paper, phase zero is the conjunction
with the giant in front, $T_{\rm conj} - \porb/2$ in their ephemeris (Table~\ref{tab:params}).\label{fn:tconj}}

Taken at face value, the \Gaia\ RVs also prefer a non-zero eccentricity, $e = 0.026 \pm 0.005$. This is the same
signal as the $\porb/2$ harmonic (0.68~\kms) in the DR4 long-period-variable model. However, it is not seen in the HERMES
RVs from the same interval ($0.21 \pm 0.11$~\kms, at a different phase). Moreover, all ground-based RVs
from 1997--2024 combined give only $e = 0.007$ (16th--84th percentile range 0.005--0.012), consistent with
\citet{Hinkle2025}. We suspect that the apparent eccentricity in the \Gaia\ data reflects jitter that is correlated
within \Gaia's observing bursts (see Section~\ref{sec:systematics}), and we adopt a circular orbit throughout. Note that
$e \simeq 0.007$ would change the photocentre orbit by only $\simeq 0.003$~mas.

\begin{figure*}
  \includegraphics[width=\textwidth]{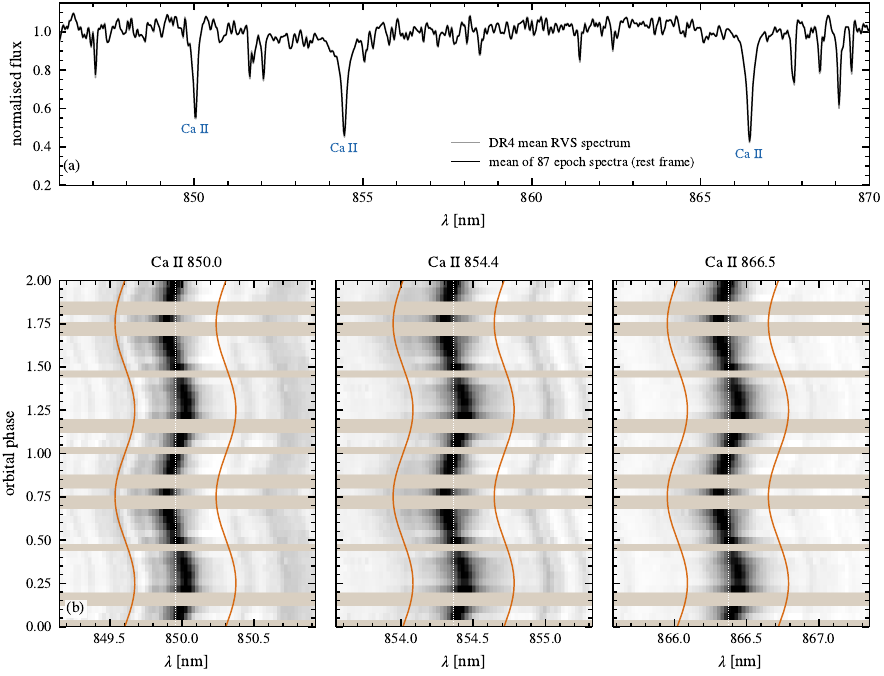}
  \caption{\Gaia\ DR4 RVS spectra of T CrB. \textbf{(a)} The mean of the 87 epoch spectra, each shifted to the rest frame with
  its own RV (black), compared with the DR4 mean RVS spectrum (grey). Wavelengths are in vacuum. \textbf{(b)} Trailed
  spectra around the Ca\,\textsc{ii} triplet lines in the observed frame, binned in orbital phase (shown twice;
  bins without data are shaded). The orange curves trace the line positions predicted by the \Gaia\ RV orbit, offset
  by $\pm0.35$~nm so as not to hide the lines.}
  \label{fig:rvs}
\end{figure*}

The epoch RVS spectra themselves are also illuminating (Fig.~\ref{fig:rvs}). Cross-correlating them against
their mean shows that they are in the observed (barycentric) frame, with shifts that track the epoch RVs (slope
$0.99$, scatter $0.2$~\kms). The Ca\,\textsc{ii} triplet lines visibly follow the orbit in a trailed spectrogram. As
we shall see in Section~\ref{sec:veiling}, the strengths of the absorption lines also vary in step with the
hot-component light.

\section{The Astrometric Orbit}
\label{sec:astrometry}

\subsection{The model}
\label{sec:model}

\Gaia\ measures one-dimensional positions along its scan direction. For each transit, we average the abscissae
of the CCDs used in the astrometric solution, with inverse-variance weights. Within the 202 transits that the
astrometric solution used, it retained essentially every valid CCD observation, but it rejected 28 transits
entirely. Since this outlier rejection is based on a single-star model, it could in principle remove data that
are displaced by the orbit. We therefore repeated our baseline fit with all valid CCD observations, including 11 of
the rejected transits (the others contain no usable measurements, or only measurements with errors of 0.5--7~mas).
This changes $i$ by $0.1^\circ$, $\alpha$ by less than 0.005~mas and $\varpi$ by 0.008~mas, so we retain the
astrometric-solution selection. We then model the along-scan abscissa $w_k$ of transit $k$ as
\begin{equation}
\begin{split}
  w_k = {} & \Delta\alpha^*\sin\psi_k + \Delta\delta\cos\psi_k + \tau_k(\mu_{\alpha^*}\sin\psi_k + \mu_\delta\cos\psi_k)
          + \varpi\,\Pi_k \\
        & + s_k\left[(BX_k + GY_k)\sin\psi_k + (AX_k + FY_k)\cos\psi_k\right] \\
        & + \Delta w_k,
\end{split}
  \label{eq:abscissa}
\end{equation}
where $\psi_k$ is the scan angle, $\Pi_k$ the along-scan parallax factor and $\tau_k$ the time from J2017.5. The
five astrometric parameters are the offsets $\Delta\alpha^*$ and $\Delta\delta$ of the source's position at J2017.5
from the reference position used for the abscissae (in right ascension, with $\alpha^* \equiv \alpha\cos\delta$, and
declination), the proper motion $(\mu_{\alpha^*}, \mu_\delta)$ and the parallax $\varpi$. $A, B, F, G$ are the
Thiele--Innes constants of the photocentre orbit. They are equivalent to the Campbell elements: the photocentre
semi-major axis $\alpha$ (in mas; not to be confused with right ascension), the inclination $i$, the position
angle of the ascending node $\Omega$ and the argument of periastron $\omega$. For a circular orbit, $X_k = \cos M_k$ and
$Y_k = \sin M_k$, with $M_k$ the mean anomaly. The factor $s_k$ lets the photocentre orbit follow the
transit-to-transit changes in the hot-light fraction $f_{{\rm hot},k}$, which we measure from the epoch XP spectra
(Section~\ref{sec:xp}). Hot light emitted at a distance $\lambda\,a_\mathrm{RG}$ from the giant, towards the WD, pulls
the photocentre inwards by $\lambda f_{\rm hot}\,a_\mathrm{RG}$, where $a_\mathrm{RG}$ is the semi-major axis of the giant's
orbit about the centre of mass. Hence
\begin{equation}
  s_k = \frac{1 - \lambda f_{{\rm hot},k}}{1 - \lambda\langle\fhot\rangle},
  \label{eq:lambda}
\end{equation}
where $\langle\fhot\rangle = 0.21$ is the mean over the transits. The response parameter $\lambda$ is 0 for hot light
centred on the giant, 1 for light centred on the centre of mass, and $a/a_\mathrm{RG} = M_{\rm tot}/\Mwd$ for light
from the WD. The two orbit parameters measure different things. The semi-major axis $\alpha$ is the \emph{size} of
the photocentre orbit at the mean hot-light fraction, whereas $\lambda$ measures its \emph{response} to changes in
the hot-light fraction, which varies by a factor of $\simeq 3$ during the DR4 interval. $\lambda$ is therefore set by
the relative changes of $f_{{\rm hot},k}$, not by their absolute calibration, and it is only weakly correlated with
$\alpha$ ($\rho = -0.22$). We fit it as a free parameter, with a flat prior $-2 < \lambda < 3.3$. $\Delta w_k$ contains
the systematic terms described below. The RV of the giant is $v = \gamma + \Krg\cos(\omega + M)$, where $\omega$ is
shared with the astrometric orbit, since the photocentre moves with the giant. In effect, the RVs fix the timing of
the orbit, the astrometry fixes its size and orientation on the sky, and together they remove the usual
$180^\circ$ ambiguity in the position angle of the ascending node, $\Omega$. We marginalize analytically over the
five astrometric parameters and the linear systematic terms, and sample the remaining parameters with \textsc{emcee} \citep{ForemanMackey2013}. These
are $\alpha$, $\lambda$, $\cos i$, $\Omega$, $\omega$, $\Krg$, $\gamma$ and the noise terms. A noise floor
is added in quadrature to the formal errors of each data set.

\subsection{Two systematic effects}
\label{sec:systematics}

A first fit with no systematic terms recovers the orbit at high significance, but it requires a per-transit noise
floor of 0.147~mas. This is four times the median formal error. More tellingly, five single stars of similar
brightness within $0.4^\circ$ of T CrB, which share its scanning law, need only 0.02--0.07~mas. The excess noise is
therefore specific to T CrB.

\begin{figure}
  \includegraphics[width=\columnwidth]{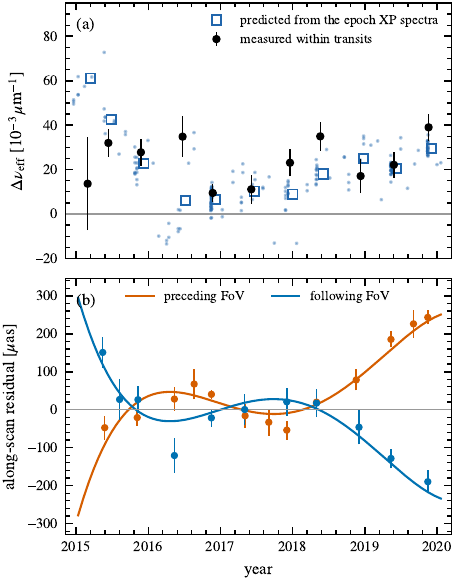}
  \caption{The two astrometric systematics of T CrB. \textbf{(a)} Chromatic error $\Delta\nu_{\rm eff} =
  \nu_{\rm used} - \nu_{\rm true}$, measured within the transits from the slope of the CCD centroids against their
  colour factors (half-year means, black), and predicted from the epoch XP spectra (individual epochs, dots; averaged
  over the same transits, open squares). \textbf{(b)} Along-scan residuals of the two fields of view (data minus
  orbit, astrometric parameters and chromatic shift; binned), with the fitted field-of-view terms: a constant offset
  for each field and a fourth-order drift of their difference.}
  \label{fig:systematics}
\end{figure}

\textit{Chromaticity.} The residuals of this first fit are strongly correlated with the per-transit colour factor
\texttt{colour\_factor\_al}, i.e.\ the derivative of the centroid with respect to the effective wavenumber
$\nu_{\rm eff}$ (Spearman $\rho = +0.57$, $p \simeq 5 \times 10^{-19}$). The astrometric solution assumes a single
$\nu_{\rm eff} = 1.3305~\mu$m$^{-1}$ for T CrB; an error $\Delta\nu_{\rm eff}$ in this value shifts each transit by
$\Delta\nu_{\rm eff}$ times its colour factor. Since T CrB's colour changed during the super-active state, such errors
are expected, but we do not need to fit them. $\nu_{\rm eff}$ is the photon-weighted mean inverse wavelength over the
BP and RP passbands \citep{Lindegren2021}, which we compute for each epoch from our decomposition of the XP spectra
(Section~\ref{sec:xp}). For 52 nearby giants, these synthetic values reproduce \Gaia's relation between colour and
$\nu_{\rm eff}$ with a slope of 1.00 and a scatter of $0.001~\mu$m$^{-1}$, after a constant offset of
$0.030~\mu$m$^{-1}$, which we remove. The prediction can be checked directly. The colour factor varies by
$\simeq 5$~mas\,$\mu$m across the CCDs of a single transit, so the slope of the CCD centroids against their colour
factors measures $\Delta\nu_{\rm eff}$ transit by transit, independently of the orbit and of all fitted terms. This
gives a mean of $+0.023 \pm 0.002~\mu$m$^{-1}$ and follows the XP prediction from year to year with no adjustable
parameter (Fig.~\ref{fig:systematics}a; a fitted scale factor is $0.70 \pm 0.14$). We therefore include the
predicted chromatic shift in $\Delta w_k$, with no free parameters.

\textit{Fields of view.} The chromatic shift is needed, but it is not sufficient: it lowers the noise floor only to
0.13~mas, and the residuals remain correlated with the colour factor multiplied by time. This is not caused by a
change of T CrB's colour. The transit-averaged colour factor differs systematically between \Gaia's two fields of view (medians $+1.5$
and $-0.4$~mas\,$\mu$m), which are separated by $106.5^\circ$ along the scan, and the residuals of the two fields
drift apart, almost symmetrically, by $\simeq 0.5$~mas over the mission (Fig.~\ref{fig:systematics}b). A
time-dependent chromatic term can absorb much of this drift, but the CCD-level measurement above rules out the large
change in $\nu_{\rm eff}$ that such a term would imply. We therefore model the drift directly, as a constant
along-scan offset for each field of view plus a fourth-order polynomial in time for their difference (six
parameters). This improves the fit by $\Delta\chi^2 = 355$ at fixed noise floor, lowers the floors to 0.055 and
0.084~mas (preceding and following field), and leaves no correlation between the residuals and the colour factor
($\rho = 0.02$). Higher or lower polynomial orders, or a separate polynomial for each field, change $i$ by less than
$1^\circ$ (Section~\ref{sec:discussion}). The reddest of our five control stars, an M giant with BP$-$RP $= 2.99$,
shows a drift in the same sense with about a third of the amplitude, but no chromatic error within its transits; the four
bluer controls show neither (Appendix~\ref{app:tests}). The drift is therefore instrumental, but specific to the source
rather than to the instrument as a whole. The basic angle between the two fields of view does vary at the mas level,
but these variations are calibrated from the stellar data and would affect all of the controls alike
\citep{Mora2026}. A more likely origin is the colour calibration of the DR4 astrometric solution. In addition to the
image-profile chromaticity described by the colour factor, it fits a large-scale colour correction, linear and
quadratic in $\nu_{\rm eff} - 1.43~\mu$m$^{-1}$, with independent parameters for each field of view and each
$\simeq 62$-d time interval \citep{Hernandez2026}. Its coefficients evolve with time and differ between the fields,
but are similar across the CCDs of a field. An error in it for a given source would therefore be nearly uniform
across the CCDs of a transit, invisible to the CCD-level test, and different in the two fields, as observed.
Consistent with this, only the two sources redder than the reference wavenumber show the drift: T CrB and the
M giant, with $\nu_{\rm eff} - 1.43 = -0.10$ and $-0.18~\mu$m$^{-1}$, whereas the four bluer controls span $-0.04$
to $+0.20~\mu$m$^{-1}$. Its amplitude is not set by colour alone, however, and it does not follow the epoch-to-epoch
changes of T CrB's colour or brightness. A plausible reason is that a single effective wavenumber does not fully
describe the chromatic image shifts of atypical spectra \citep{Lindegren2021}, such as T CrB's composite of an
M giant, a hot continuum and emission lines. Indeed, within its transits the image profiles respond as if T CrB were
$\simeq 0.02~\mu$m$^{-1}$ redder than the effective wavenumber that DR4 derived from its own BP/RP spectra. We have
not been able to confirm this mechanism directly, so we model the drift empirically. A change of readout configuration is
another plausible culprit for a bright, variable source: T CrB is observed with gated CCDs, and 25 of its 202
transits (mostly in 2015--2016, when it was brightest) used a different gate from the rest. However, a separate offset
for these transits does not improve the fit ($\Delta\chi^2 = 2.1$, $p = 0.15$).

How much do these corrections matter? Without them, the inclination is $62.7^\circ$. The chromatic shift alone
raises it to $63.3^\circ$, the field-of-view terms alone to $66.1^\circ$, and both together give the final
$66.0^\circ$. To test whether the field-of-view correction is trustworthy, we injected T CrB's orbit and its fitted
field-of-view terms into the real abscissae of the five control stars (100 noise realizations each). We then fitted
them with and without these terms. Without them, the recovered inclination is biased low by 0.7--1.4$^\circ$ at
T CrB's particular orbit--scan geometry. With them, the bias is $\lesssim 0.3^\circ$, and on data without such a
drift the correction costs little precision. We are therefore confident that the corrected model is the appropriate
one (see also Appendix~\ref{app:tests}). As an end-to-end check of the whole pipeline, we also applied it to the
symbiotic binary EG And, for which DR4 provides an independent astrometric orbit and ground-based spectroscopic
orbits are available. We recover both (Appendix~\ref{app:control}).

\subsection{Results}
\label{sec:astroresults}
\begin{figure*}
  \includegraphics[width=\textwidth]{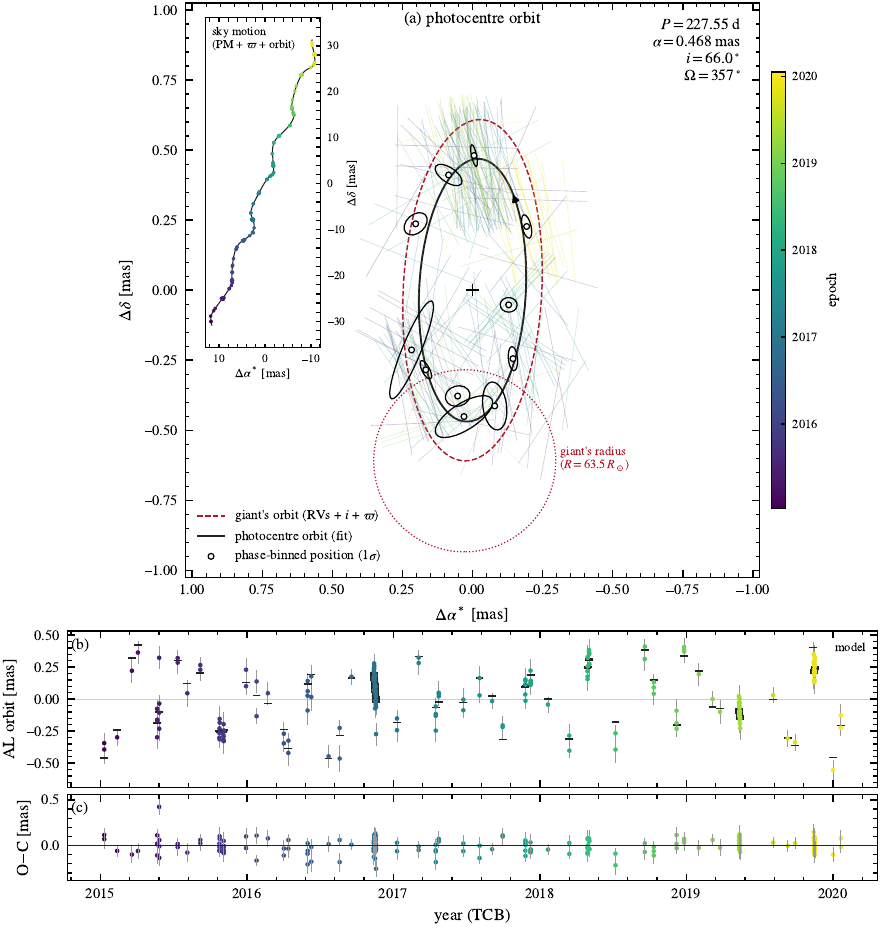}
  \caption{The astrometric orbit of T CrB from \Gaia\ DR4 epoch astrometry (baseline joint fit; data corrected
  for the chromatic shift and the fitted field-of-view terms; colour gives the epoch). \textbf{(a)} The photocentre orbit
  (solid). Each transit measures only its along-scan position, so it is drawn as a faint line perpendicular to the
  scan direction, offset from the model by its residual. Open circles with 1$\sigma$ ellipses are 2-D positions from
  the transits in 12 orbital-phase bins, combined over their different scan angles; they are shown for
  illustration only, since the fit uses the individual along-scan measurements. The dashed ellipse is the
  giant's own orbit, from $\Krg$, $\porb$, $i$ and $\varpi$; the dotted circle shows the giant's angular radius
  ($R = 63.5~\Rsun$; \citealt{Hinkle2025}). 
  The cross marks the centre of mass and the arrow the direction of
  motion. Note that the photocentre orbit is clearly \emph{smaller} than the giant's orbit
  (Section~\ref{sec:combined}). \textbf{Inset:} the full apparent motion on the sky (proper motion, parallax and
  orbit; curve) with the transits. \textbf{(b)} Along-scan orbital displacement of each transit (points) and the model
  (bars). \textbf{(c)} Residuals.}
  \label{fig:orbit}
\end{figure*}

\begin{figure*}
  \includegraphics[width=\textwidth]{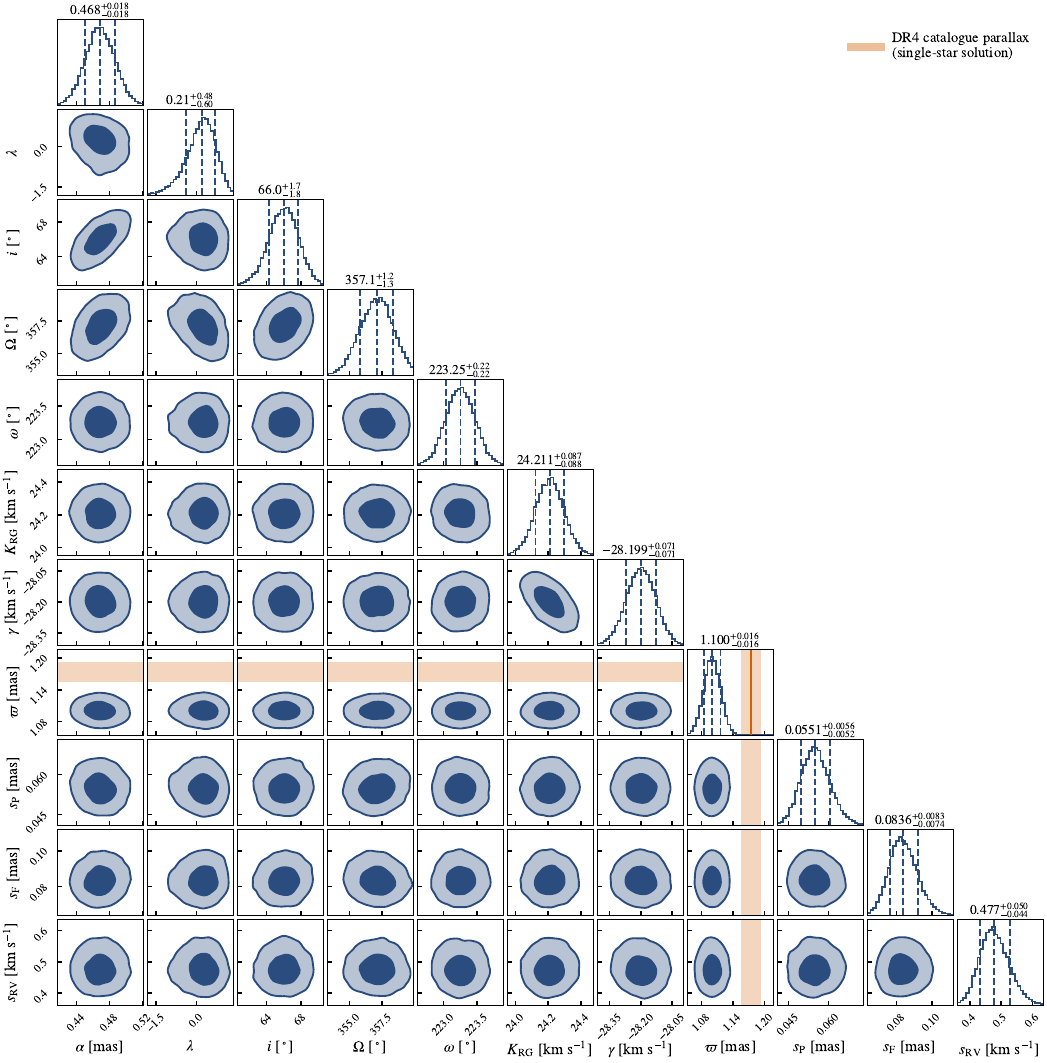}
  \caption{Posterior distribution of the baseline joint fit. The parameters are the photocentre semi-major axis
  $\alpha$, the response parameter $\lambda$ (equation~\ref{eq:lambda}), the inclination, the nodal and periastron angles, the RV semi-amplitude and systemic velocity, the
  parallax, the noise floors for the preceding and following fields of view, and the RV jitter. Contours enclose
  39 and 86 per cent of the samples. The five astrometric parameters are marginalized analytically, and the
  parallax is drawn from its conditional posterior for each sample. The orange band shows the DR4 catalogue parallax
  ($\pm 1\sigma$), which comes from a single-star solution. Both parallaxes are corrected for the DR4 parallax bias
  \citep{Lindegren2026}; the difference between them is due to the orbital motion (Section~\ref{sec:astroresults}).}
  \label{fig:corner}
\end{figure*}

The orbit is shown in Fig.~\ref{fig:orbit}, and the posterior distribution in Fig.~\ref{fig:corner}. All fitted and
derived parameters are listed in Table~\ref{tab:params}, together with the corresponding values from the DR4
catalogue. We find
$\alpha = 0.468 \pm 0.018$~mas, $i = 66.0 \pm 1.7^\circ$ and $\Omega = 357.1 \pm 1.3^\circ$.\footnote{We use the
convention of \Gaia's combined astrometric--spectroscopic solutions: $\Omega$ is the position angle of the
ascending node, i.e.\ the node at which the giant (and the photocentre) moves \emph{away} from us, and
$i < 90^\circ$ corresponds to counter-clockwise (direct) motion on the sky. We verified this by fitting the DR4 epoch
astrometry and RVs of six near-circular DR4 \texttt{AstroSpectroSB1} binaries with our code. We recover their
catalogued $\Omega$ to within $0.2^\circ$ (and $2.7^\circ$ for the most eccentric one, $e = 0.03$), with no
$180^\circ$ ambiguities. See also \citet[appendix~B]{Halbwachs2023} and \citet{Arenou2026}.} The response parameter is $\lambda = 0.21^{+0.48}_{-0.60}$; we discuss it in
Section~\ref{sec:location}. The parallax returned by the fit is $1.045 \pm 0.016$~mas. The DR4 tentative parallax bias for a source with
T CrB's magnitude, colour and position is $Z = -0.056$~mas \citep{Lindegren2026}, so the corrected parallax is
$\varpi = 1.100 \pm 0.016$~mas, corresponding to a distance $d = 909 \pm 13$~pc.\footnote{We do not propagate any
uncertainty in $Z$ itself. Unless stated otherwise, all parallaxes quoted from here on are corrected for $Z$.}

This parallax differs significantly from the DR4 catalogue parallax of T CrB, $1.174 \pm 0.019$~mas after the same
correction ($1.118$~mas before it): our value is smaller by $0.074 \pm 0.025$~mas ($2.9\sigma$). The difference is
caused by the binary. The catalogue solution treats T CrB as a single star, and with \Gaia's sparse sampling
part of the 227-d photocentre motion is absorbed into the parallax. We verified this directly with our own set of
transits: a single-star fit gives an (uncorrected) parallax of 1.09--1.11~mas, close to the catalogue value,
whether or not the chromatic and field-of-view terms are included. Adding the orbit lowers it by 0.04~mas in
every case. The catalogue parallax therefore places T CrB about 6 per cent too close ($852$ rather than $909$~pc), with a
formal error that does not account for this bias. The catalogue proper motion in right ascension is affected in
the same way: it differs from ours by $0.040 \pm 0.007$~mas\,yr$^{-1}$ (Table~\ref{tab:params}).

\begin{table*}
  \caption{Parameters of the baseline joint fit (Section~\ref{sec:astrometry}; medians and 16th--84th
  percentiles), compared with the corresponding single-star values from the DR4 catalogue.
  $^a$ \citet{Hinkle2025}. $^b$ Main term of the long-period-variable model of the epoch RVs (amplitude
  and mean velocity). $^c$ Conjunction with the giant in front of the WD (barycentric, TCB). $^d$ See
  Section~\ref{sec:rv}. $^e$ Position angle of the ascending node, where the giant recedes. $^f$ DR4
  parallax bias $Z = -0.056$~mas \citep{Lindegren2026}. $^g$ Along-scan offsets of the two fields of view,
  $o_{\rm P} + \Delta(\tau)$ and $o_{\rm F} - \Delta(\tau)$, with $\Delta(\tau) = \sum_{k=1}^{4} d_k\tau^k$ and $\tau$ in yr from
  J2017.5; the chromatic shift is fixed by the XP spectra (Section~\ref{sec:systematics}). $^h$ Astrometric excess noise of the single-star solution.
  $^i$ Photocentre semi-major axis at the mean hot-light fraction, and its response to changes of the
  hot-light fraction: $\alpha_k = \alpha\,(1 - \lambda f_{{\rm hot},k})/(1 - \lambda\langle\fhot\rangle)$ (equation~\ref{eq:lambda}).}
  \label{tab:params}
  \begin{tabular}{lll}
  \hline
  Parameter & Joint fit (this work) & DR4 catalogue \\
  \hline
  \multicolumn{3}{l}{\textit{Spectroscopic orbit (giant)}} \\
  \quad $\porb$ [d] & 227.5494 (fixed)$^a$ & $227.68 \pm 0.38$$^b$ \\
  \quad $T_{\rm conj}$ [BJD$-2450000$]$^c$ & $5370.60 \pm 0.14$ & -- \\
  \quad $\Krg$ [\kms] & $24.21 \pm 0.09$ & $23.87 \pm 0.09$$^b$ \\
  \quad $\gamma$ [\kms] & $-28.20 \pm 0.07$ & $-28.21 \pm 0.05$$^b$ \\
  \quad $e$ & 0 (fixed)$^d$ & -- \\
  \quad $s_\mathrm{RV}$ [\kms] & $0.48 \pm 0.05$ & -- \\
  \multicolumn{3}{l}{\textit{Photocentre orbit}} \\
  \quad $\alpha$ [mas]$^i$ & $0.468 \pm 0.018$ & -- \\
  \quad $\lambda$ (response to $\fhot$)$^i$ & $0.21^{+0.48}_{-0.60}$ & -- \\
  \quad $i$ [deg] & $66.0 \pm 1.7$ & -- \\
  \quad $\Omega$ [deg]$^e$ & $357.1 \pm 1.3$ & -- \\
  \multicolumn{3}{l}{\textit{Astrometric parameters (epoch J2017.5)}} \\
  \quad $\varpi$ (as fitted) [mas] & $1.045 \pm 0.016$ & $1.118 \pm 0.019$ \\
  \quad $\varpi$ (corrected for $Z$)$^f$ [mas] & $1.100 \pm 0.016$ & $1.174 \pm 0.019$ \\
  \quad $\mu_{\alpha^*}$ [mas\,yr$^{-1}$] & $-4.404 \pm 0.005$ & $-4.444 \pm 0.005$ \\
  \quad $\mu_\delta$ [mas\,yr$^{-1}$] & $12.072 \pm 0.008$ & $12.070 \pm 0.010$ \\
  \multicolumn{3}{l}{\textit{Systematics and noise}} \\
  \quad along-scan offset$^g$, preceding / following FoV [$\mu$as] & $-8 \pm 11$ / $25 \pm 13$ & -- \\
  \quad FoV-difference drift $d_1$$^g$ [$\mu$as\,yr$^{-1}$] & $-28.6 \pm 10.0$ & -- \\
  \quad FoV-difference drift $d_2$$^g$ [$\mu$as\,yr$^{-2}$] & $53.8 \pm 10.5$ & -- \\
  \quad FoV-difference drift $d_3$$^g$ [$\mu$as\,yr$^{-3}$] & $21.9 \pm 2.6$ & -- \\
  \quad FoV-difference drift $d_4$$^g$ [$\mu$as\,yr$^{-4}$] & $-9.0 \pm 1.9$ & -- \\
  \quad noise floor, preceding / following FoV [mas] & $0.055 \pm 0.005$ / $0.084 \pm 0.008$ & 0.24$^h$ \\
  \multicolumn{3}{l}{\textit{Derived}} \\
  \quad $f(m)$ [\Msun] & $0.3346 \pm 0.0036$ & -- \\
  \quad $f(m)/\sin^3 i$ [\Msun] & $0.439 \pm 0.018$ & -- \\
  \quad $a_\mathrm{RG}$ [AU] & $0.554 \pm 0.008$ & -- \\
  \quad $\alpha/\varpi$ [AU] & $0.426 \pm 0.018$ & -- \\
  \quad $d = 1/\varpi$ [pc] & $909 \pm 13$ & 852 \\
  \hline
  \end{tabular}
\end{table*}

Our inclination is independent of all of the assumptions that enter previous estimates. It is
$10.9^\circ$ ($\simeq 6\sigma$) higher than the $55.1^\circ$ of the baseline (\Gaia-distance) solution of \citet{Hinkle2025}, and it rules out their free-parallax
solution ($\varpi = 1.33$~mas, $i = 50^\circ$) decisively. It agrees well with the $60 \pm 5^\circ$ of
\citet{Belczynski1998} and is close to the $\simeq 67^\circ$ adopted by \citet{Stanishev2004}.

\section{Interstellar Reddening from the 2175\,\AA\ Feature}
\label{sec:uv}

The decomposition of the optical spectrum in Section~\ref{sec:xp} depends on the reddening. Published values for
T CrB range from $\ebv \simeq 0.06$ to 0.15 (Table~\ref{tab:ebv}). The frequently adopted value of 0.15
\citep{Cassatella1982} comes from \textit{IUE} spectra, which have low sensitivity near 2200~\AA. Most other
estimates lie between 0.06 and 0.08. They come from the total Galactic dust column, interstellar Na\,\textsc{i}
absorption \citep{Munari2025}, \textit{GALEX} \citep{Schaefer2023} and 3D dust maps (\citealt{Green2019}, as quoted by \citealt{Hinkle2025}). The DR4
total-extinction map \citep{Creevey2026} gives a slightly higher $A_0 = 0.294 \pm 0.018$, i.e.\ $\ebv \simeq 0.095$. Recent analyses
have adopted values anywhere in this range: 0.15 \citep{Stanishev2004}, 0.08 \citep{Hinkle2025}, 0.075
\citep{Munari2025} and 0.06 \citep{Luna2026}.

\begin{table}
  \caption{Interstellar reddening towards T CrB. Since T CrB lies $\simeq 0.7$~kpc above the Galactic plane, the
  total dust column along its line of sight is an upper limit that should be close to its actual reddening.}
  \label{tab:ebv}
  \setlength{\tabcolsep}{4pt}
  \begin{tabular}{lll}
  \hline
  Method & \ebv & Reference \\
  \hline
  \textit{IUE} ultraviolet spectra & 0.15 & \citet{Cassatella1982} \\
  Field value & $\simeq 0.06$$^a$ & \citet{FeastGlass1974} \\
  Concordance$^d$ & $0.1 \pm 0.1$ & \citet{Schaefer2010} \\
  \textit{GALEX} & 0.065 & \citet{Schaefer2023} \\
  Interstellar polarization & $\simeq 0.07$ & \citet{Nikolov2022} \\
  Interstellar Na\,\textsc{i}~D & 0.075 & \citet{Munari2025} \\
  Dust column (SFD) & $\le 0.056$ & \citet{Schlafly2011} \\
  3D dust map (Bayestar19) & 0.08$^c$ & \citet{Green2019} \\
  Dust column (\Gaia\ DR4) & $\le 0.095$$^b$ & \citet{Creevey2026} \\
  2175~\AA\ bump (\textit{HST}) & $0.10 \pm 0.02$ & this work \\
  \hline
  \end{tabular}

  \medskip
  $^a$ From $A_V = 0.2$, suggested for the field in an infrared photometry paper (as quoted by
  \citealt{Hinkle2025}), for $R_V = 3.1$.
  $^b$ From $A_0 = 0.294 \pm 0.018$. $^c$ As quoted by \citet{Hinkle2025}. $^d$ A concordance of
  eruption colours and literature values.
\end{table}

The super-active state was observed with the \textit{HST}/STIS echelle gratings E140M and E230M (programme 16486).
These spectra have been analysed by \citet{Luna2026}, who \emph{assumed} $\ebv = 0.06$. Here we measure the reddening
from them directly. We use the observations of 2022 Mar~11 (FUV+NUV) and 2022 Sep~9 (NUV). The NUV flux of the
2022 Jul~30 visit is unreliable (target offset; \citealt{Luna2026}). After masking the emission lines and the Fe\,\textsc{ii}
complexes, we define the continuum in 20 or 30~\AA\ bins as the median of the remaining pixels. Within each bin the
pixel values are distributed almost symmetrically about the median (skewness mostly below 0.3), so no residual
emission is evident. A low percentile of the pixels, as sometimes used for a lower envelope, would be biased low
by an amount that grows as the signal-to-noise ratio falls towards the blue (from $\simeq 15$ to $\simeq 5$ per
pixel), tilting the continuum and lowering \ebv. We model it as a power law, $\ln F_\lambda = c_0 + \beta x$ with $x = \ln(\lambda/2200\,\mbox{\AA})$, or
as a curved power law, which adds a term $\gamma x^2$, reddened with the extinction law of \citet{Cardelli1989} with
the optical coefficients of \citet{ODonnell1994} ($R_V = 3.1$). We explored 48 combinations of these choices: two
visits, the two continuum models, three fitted wavelength ranges (1250--3100, 1600--3100 and 1700--2900~\AA), bin
widths of 20 and 30~\AA, and the plain or a $2.5\sigma$-clipped median in each bin. (For the NUV-only September visit
the first two ranges coincide, leaving 40 distinct fits.)

\begin{figure*}
  \includegraphics[width=\textwidth]{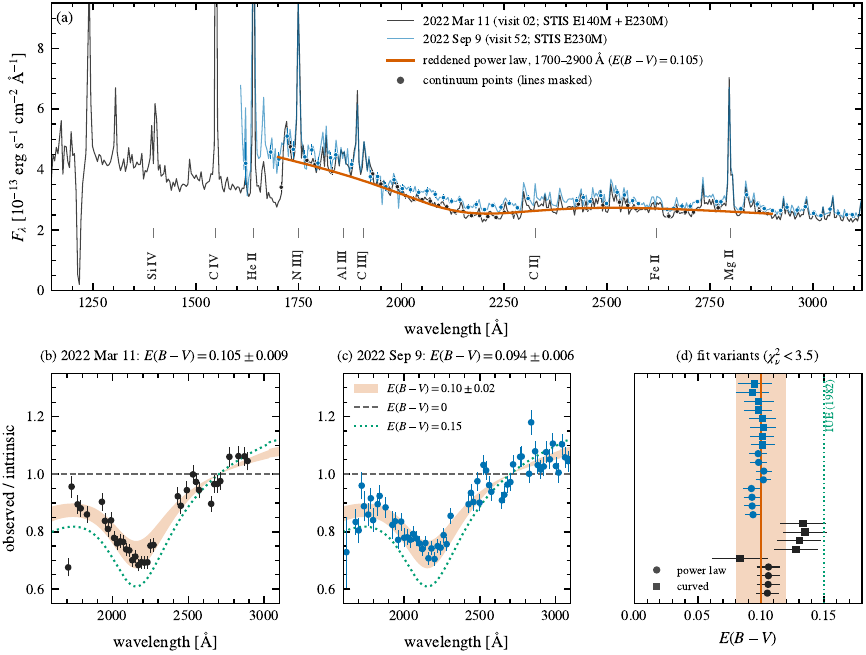}
  \caption{The reddening towards T CrB from the 2175~\AA\ feature. \textbf{(a)} \textit{HST}/STIS spectra of 2022 Mar~11
  (E140M+E230M; black) and 2022 Sep~9 (E230M; blue), binned to 4~\AA, with the main emission lines marked. Points
  show the continuum (median of each bin, lines masked) used in the fit. The orange curve is the best-fitting reddened
  power law for the March spectrum, over its fitted range. \textbf{(b, c)} Continuum points divided by the fitted intrinsic
  power law, normalized at 2700~\AA, compared with the transmission for $\ebv = 0$ (dashed), $0.10 \pm 0.02$ (band)
  and 0.15 (dotted). \textbf{(d)} \ebv\ from all fit variants with acceptable $\chi^2_\nu$ (circles: power law; squares:
  curved power law), with the adopted value and the \textit{IUE} value of \citet{Cassatella1982}.}
  \label{fig:uv}
\end{figure*}

The 2175~\AA\ feature is clearly detected (Fig.~\ref{fig:uv}). Power-law fits over 1700--2900~\AA\ (March)
and 1612--3100~\AA\ (September) give $\ebv = 0.105 \pm 0.009$ and $0.094 \pm 0.006$, respectively. The 25 fits
with $\chi^2_\nu < 3.5$ lie in the range 0.083--0.135, with a median of 0.101 (16th--84th percentiles 0.093--0.109).
Fits that extend into the FUV are poor ($\chi^2_\nu \simeq 6$--7), because the
FUV continuum is not a power law -- it contains two-photon, Balmer-continuum and disc emission -- so we discard
them. We adopt $\ebv = 0.10 \pm 0.02$. This lies at the upper end of the low-reddening estimates above and agrees
with the DR4 total-extinction map; it is $2\sigma$ above the SFD dust column. It excludes $\ebv = 0$ and lies
$2.5\sigma$ below the \textit{IUE} value.

\section{The Hot Component's Contribution to the Optical Light}
\label{sec:xp}

\subsection{Forward modelling the epoch BP/RP spectra}

The size of the photocentre orbit depends on how much of the light comes from the hot component. The DR4 epoch XP
spectra let us measure this transit by transit. These spectra are internally calibrated, so we fit them in
\Gaia's own data space by forward-modelling physical spectra. The DR4 XP instrument model (response, dispersion and
line-spread function), as implemented in the simulator of the \textsc{GaiaXPy} package (v3.0.0;
\citealt{RuzMieres2026,GaiaXPy2026}; see also \citealt{Montegriffo2026}), is linear in the
input spectrum. We can therefore tabulate it once as a response matrix, which reproduces direct simulations to a
few parts in $10^6$.

For each epoch, we fit the XP spectrum (normalized by the $G$ flux of the same transit) as a non-negative
combination of (i) a giant, (ii) a blackbody hot continuum, (iii) a hydrogen nebular continuum
($T_e = 10^4$~K) and (iv) groups of emission lines (H$\alpha$; the higher Balmer lines with Case~B ratios;
He\,\textsc{i}; He\,\textsc{ii}; O\,\textsc{i}). The giant is taken from an empirical family of M-giant spectra:
the calibrated DR4 mean XP spectra of 52 luminous giants with spectral types M0--M6 within 333~pc of the Sun and
at $|b| > 25^\circ$, where reddening is negligible, fitted at each wavelength as a smooth function of their
intrinsic colour $G_{\rm BP} - G_{\rm RP}$. This colour is a global free parameter. It is related to $T_{\rm eff}$
through the spectral types of the template stars, and we apply a Gaussian prior $T_{\rm eff} = 3460 \pm
100$~K, which spans the RVS-based value of \Gaia\ DR4 (3420~K) and the literature value of $3500 \pm 100$~K
\citep{Hinkle2025}. All components are reddened with $\ebv = 0.10$ and normalized to unit $G$ flux with the official DR4 $G$
passband (v3.5; \citealt{Evans2026,Montegriffo2026}). The fitted coefficients are therefore directly the $G$-band light fractions. As a
check, the fractions sum to $1.00$ (16th--84th percentile range 0.98--1.02).

The blackbody has a global temperature and a free amplitude in each epoch, which we express as a projected
radius $R$ at the distance of T CrB, via $F_\lambda = \pi B_\lambda(T)\,(R/d)^2$. It is the simplest description of
optically thick emission and makes no assumption about the geometry of the emitting gas. A cool blackbody could
in principle take over part of the giant's light. We guard against this in two ways: the giant's colour is fixed
by the data (Section~\ref{sec:xpresults}), and the RVS spectra test directly whether the fitted hot light
dilutes the giant's absorption lines as it should (Section~\ref{sec:veiling}).
\begin{figure*}
  \includegraphics[width=\textwidth]{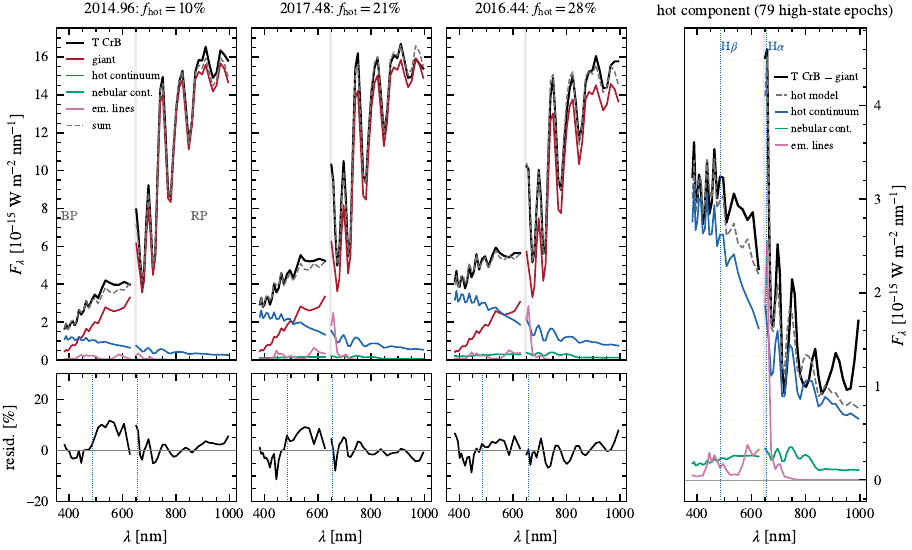}
  \caption{Forward-modelled decomposition of the \Gaia\ DR4 epoch XP spectra of T CrB ($\ebv = 0.10$).
  \textbf{Left three columns:} epochs with low, median and high hot-light fractions. Shown are T CrB (black), the
  giant (red), the blackbody hot continuum (blue), the nebular continuum (green), the emission lines (pink) and the sum (dashed), with
  residuals below. BP and RP are plotted separately; the grey band marks the junction. Wavelengths use the DR4
  dispersion relation, and fluxes are put on a physical scale with a transfer function derived from T CrB's
  externally calibrated mean spectrum. \textbf{Right:} the observed hot spectrum (T CrB minus the fitted giant),
  averaged over the high-state epochs, compared with the hot-component model and its parts.}
  \label{fig:xpdecomp}
\end{figure*}

\subsection{Results}
\label{sec:xpresults}

At $\ebv = 0.10$, the hot component contributes $\fhot = 21.0$ per cent of the $G$-band light, averaged over the DR4
interval (20.2--21.8 per cent for $\ebv = 0.08$--0.12). Of this, the blackbody accounts for 16.2 per cent, the
nebular continuum for 2.2 per cent and the emission lines for 2.0 per cent. The blackbody temperature is well
determined, $T \simeq 9000$~K (8000 and 10\,000~K fit significantly worse), and its projected radius is
$R \simeq 3.0~\Rsun$ (2.6--3.4~\Rsun\ for the 16th--84th percentiles of the epochs), corresponding to
$L \simeq 54~\Lsun$. The hot fraction evolves strongly with time. It rises from $\simeq 13$ per cent in 2014 to
$\simeq 25$ per cent in 2016, and then declines to $\simeq 19$ per cent in 2019 (Fig.~\ref{fig:lightcurve}d),
while the projected radius changes from 2.2 to 3.4 and 2.8~\Rsun. Fig.~\ref{fig:xpdecomp} shows example
decompositions. Note that this is far from the claim that the giant dominates redward of $B$ ``by orders of
magnitude'' \citep{Schaefer2023}, but it is consistent with the significant hot-component contribution found by
\citet{Munari2025}.

The remaining residuals are at the 5--10 per cent level. They point to modest inadequacies in both the giant
template and the hot-component model -- for example, the Ca\,\textsc{ii} triplet emission in RP is not modelled.
The giant's intrinsic colour is sharply determined by the data, $G_{\rm BP} - G_{\rm RP} = 2.80$, which
corresponds to $T_{\rm eff} \simeq 3560$~K on the spectral-type scale of the template stars. This agrees with the
independent estimates above, and the prior has no effect on the result. The main uncertainty in $\fhot$ is
therefore not the giant's colour, but the fact that real giants of the same colour differ from the family mean.
To quantify this, we repeated the fit using, in turn, each of the 13 family giants within 0.25~mag of T CrB's
colour as the template. We keep each star's own spectrum, but shift it along the family relation so that its
colour remains a free parameter. The resulting hot fractions span 19.3--23.1 per cent (16th--84th percentiles;
full range 17--28 per cent), with blackbody temperatures of 7000--12\,000~K. We adopt $\fhot = 0.21 \pm 0.02$.

As a check on the spectral model of the hot continuum, we also replaced the blackbody with a physical, optically
thick, steady-state disc around the WD, with $\dot M$ free in each epoch and the absolute flux fixed by our
inclination and distance ($\Mwd = 1.30~\Msun$, Nauenberg radius, outer radius $28~\Rsun$; the outer radius makes no
difference). This model fits slightly worse ($\chi^2$ per pixel 10.30, compared with 10.01) and gives
$\fhot = 17.6$ per cent, because the disc spectrum is bluer. More importantly, it requires
$\dot M \simeq (6$--$7) \times 10^{-7}~\Msun\,{\rm yr}^{-1}$ (for $\Mwd = 1.4$--$1.1~\Msun$) to supply the optical
hot light. This is at or above the rate for steady nuclear burning and incompatible with recurrent-nova behaviour.
The optical hot continuum is therefore presumably dominated by irradiated or otherwise heated gas rather than by
local viscous heating. Its luminosity, $L \simeq 54~\Lsun$, is modest: if it were powered by accretion onto the
WD, it would need only $\dot M \sim 10^{-8}~\Msun\,{\rm yr}^{-1}$, not counting any hotter gas that emits only in the
ultraviolet.

\subsection{An independent check: veiling of the RVS spectra}
\label{sec:veiling}

The epoch RVS spectra provide an independent test of the decomposition at $\simeq 860$~nm. This is precisely
where it is hardest to separate the giant from any cool hot-component light. If the hot light varies, the giant's
absorption lines should be diluted in proportion. We shift each epoch spectrum to the giant's rest frame and fit
it as a scaled copy of the median spectrum, plus a linear pseudo-continuum term. The scale factor $s_k$ measures
the line depths at epoch $k$. The Ca\,\textsc{ii} triplet tracks the XP hot fraction closely ($\rho = -0.89$,
$p \simeq 10^{-28}$, 83 epochs with both spectra), but it changes about five times more than dilution alone can
explain. These lines are evidently being filled in by Ca\,\textsc{ii} emission that strengthens with the hot
component, so we exclude them. We also exclude P14 and the N\,\textsc{i} lines, which show weak emission. The
remaining lines are weaker and their depths noisier, but they still anti-correlate with the hot fraction
($\rho = -0.50$, $p \simeq 2 \times 10^{-6}$). We fit $s_k = A\,(1 - \beta f_k)$, where $f_k$ is the
decomposition's featureless hot fraction in the RVS window (6.4 per cent on average for our baseline) and $\beta$
is the ratio of observed to predicted veiling. This gives $\beta = 1.07^{+0.13}_{-0.14}$ (1.02--1.13 for
$\ebv = 0.08$--0.12, and 1.0--1.2 for different line masks), consistent with unity. The RVS spectra thus
confirm both the amount and the variability of the hot light at 860~nm. They also discriminate between
alternatives. The physical disc ($\fhot \simeq 18$ per cent) gives $\beta = 1.31 \pm 0.16$. Of the single-giant
templates, those giving the lowest and highest hot fractions (17 and 28 per cent) give $\beta = 1.50 \pm 0.19$
and $0.74 \pm 0.10$, respectively, and weighting all 13 template fits by their agreement with the RVS veiling gives
$\fhot = 21.4 \pm 1.3$ per cent, consistent with our adopted value. An earlier decomposition with empirical A-star
templates for the hot light ($\fhot \simeq 12$ per cent) gives $\beta \simeq 2.1$. Finally, adding a second, cool
(2500--5000~K) blackbody improves the XP fit and raises $\fhot$ to 31--35 per cent, but the line depths do not
follow its large epoch-to-epoch variations at all ($\beta \simeq 0$). Such a component evidently absorbs
imperfections of the giant template rather than describing real hot light. Note that this test is insensitive
to any constant veiling, which is absorbed by $A$. It constrains the variable hot light, whereas the absolute
$\fhot$ rests on the XP decomposition.

\textit{The Ca\,\textsc{ii} emission.} The emission that fills the Ca\,\textsc{ii} triplet carries information of
its own. We measured it in each epoch as the residual flux in the three lines (within $\pm 250$~\kms\ of the giant's
velocity) after fitting the spectrum outside these lines as a diluted copy of the median spectrum. Its strength
follows the hot fraction closely ($r = 0.89$, 88 epochs), and its velocity centroid follows the orbital motion of
the WD rather than that of the giant (Spearman $\rho = 0.73$, $p \simeq 10^{-7}$, 40 epochs with clear emission).
The clearest example is 2017 September~29, when the hot component was at its brightest of the mission
($\fhot \simeq 30$ per cent, and the brightest \Gaia\ epoch photometry). On that date the emission is
double-peaked, with peaks at $-10$ and $+90$~\kms\ relative to the giant, symmetric about the WD's expected velocity
at that phase ($\simeq +37$~\kms). This is what a rotating disc around the WD would produce. The strength of the
emission on that date is as expected from the hot fraction; what is unusual is how cleanly the profile is resolved.
The emission is not a reliable tracer of the WD's orbital velocity, however. A fit to its centroids gives a
semi-amplitude of $35 \pm 11$~\kms, twice the largest value allowed for the WD by our inclination and mass function
($q\,\Krg \lesssim 20$~\kms\ for $\Mwd \le 1.44~\Msun$), and a mean redshift of $\simeq 24$~\kms\ relative to the
giant. The Ca\,\textsc{ii} emission therefore arises on the WD's side of the binary, plausibly in the outer disc,
but probably with contributions from asymmetric structures such as a hot spot or stream, as is common in accreting
binaries. Since all of the emission lines together make up only $\simeq 2$ per cent of the $G$-band light, this
does not conflict with the light-weighted centre of the hot light lying near the centre of mass
(Section~\ref{sec:location}).

\section{Combining the Constraints}
\label{sec:combined}

\subsection{Component masses}
\label{sec:masses}

With $\Krg$ and $\porb$, the mass function is $f(m) = 0.3345 \pm 0.0037~\Msun$. The astrometric inclination
then gives $\Mwd^3/(\Mwd+\Mrg)^2 = f(m)/\sin^3 i = 0.439^{+0.020}_{-0.017}~\Msun$. The WD mass still depends
on the giant mass, which \Gaia\ cannot constrain directly (Section~\ref{sec:location}). For
$\Mrg = 0.69~\Msun$ \citep{Hinkle2025}, $0.93~\Msun$ \citep{Munari2025} and $1.12~\Msun$ \citep{Stanishev2004}, we
obtain $\Mwd = 1.13$, 1.30 and $1.41~\Msun$, respectively, each with an uncertainty of $\pm 0.03~\Msun$.
Equivalently, a WD with $\Mwd = 1.37~\Msun$ requires $\Mrg = 1.05 \pm 0.05~\Msun$. The solution of
\citet{Hinkle2025} -- a near-Chandrasekhar WD with a $0.69~\Msun$ giant -- is therefore inconsistent with the
\Gaia\ inclination.

\subsection{Where does the hot light come from?}
\label{sec:location}

The photocentre lies between the two stars, at the light-weighted mean of the positions of all emitting
components. Let the giant lie at a distance $a_\mathrm{RG}$ from the centre of mass and the WD at $a_\mathrm{WD}$ on the
opposite side, so that $a = a_\mathrm{RG} + a_\mathrm{WD}$. Then each non-stellar component $j$, with $G$-band light fraction
$f_j$ and position $x_j$ along the line joining the stars, shifts the photocentre towards the WD by
$f_j\,(a_\mathrm{RG} - x_j)$. The ``lever arm'' $a_\mathrm{RG} - x_j$ ranges from $a$ for light emitted at the WD, through
$a_\mathrm{RG}$ for light centred on the centre of mass, to zero for light emitted at the giant. The measured shortfall of
the photocentre orbit with respect to the giant's orbit is therefore
\begin{equation}
  a_\mathrm{RG} - \alpha/\varpi = \sum_j f_j\,(a_\mathrm{RG} - x_j).
  \label{eq:leverarm}
\end{equation}
\Gaia\ gives $a_\mathrm{RG} = a_\mathrm{RG}\sin i/\sin i = 0.554 \pm 0.008$~AU from $\Krg$, $\porb$ and $i$, and
$\alpha/\varpi = 0.426 \pm 0.018$~AU. The shortfall is therefore $0.129 \pm 0.023$~AU. Note that this
relies on the orbit-fit parallax: the catalogue parallax would give a spuriously small shortfall. It also depends
on the parallax zero-point correction: without it, the shortfall would be $0.106$~AU, and the size-based $\lambda$
derived below would drop from 1.11 to 0.91, further from the WD value. By contrast, $i$, $\alpha$
and the component masses do not depend on the parallax at all.

It is convenient to express the shortfall as an effective lever arm in units of the giant's orbit,
$\lambda = \sum_j f_j\,(a_\mathrm{RG} - x_j)/(\fhot\,a_\mathrm{RG})$. This is the same response parameter as in
equation~(\ref{eq:lambda}): 0 for light centred on the giant, 1 for light centred on the centre of mass, and
$a/a_\mathrm{RG} = M_{\rm tot}/\Mwd$ for light from the WD. For the masses of Section~\ref{sec:masses} the WD value is 1.61, 1.72
and 1.79 for $\Mrg = 0.69$, 0.93 and $1.12~\Msun$; all of the hot light at the WD would thus produce a shortfall of
0.19--0.21~AU. We have two largely independent measurements of $\lambda$, because the size and the response of the
photocentre orbit are separate parameters of the fit (Section~\ref{sec:model}).

\textit{The size of the orbit.} With $\langle\fhot\rangle = 0.21 \pm 0.02$ over the astrometric transits, the
shortfall gives $\lambda = 1.11 \pm 0.22$, which is 2.2--3.1$\sigma$ below the WD value. This measurement depends on
the absolute calibration of $\fhot$, on the parallax and on $a_\mathrm{RG}$.

\textit{The response of the orbit.} The fit measures $\lambda$ directly from the way the photocentre orbit shrinks
and grows as the hot-light fraction changes between transits: $\lambda = 0.21^{+0.48}_{-0.60}$, which is
2.9--3.3$\sigma$ below the WD value. Since $\alpha$ absorbs the overall size of the orbit, this measurement uses only
the relative changes in $\fhot$, not its calibration. It is, however, sensitive to the model of the field-of-view
drift, because both the drift and the hot-light fraction vary smoothly over the mission: drifts of third and fifth
order give $\lambda = 0.57$ and 0.50, and a separate quadratic for each field of view gives 1.01. The size-based
measurement is much less sensitive ($\lambda = 1.06$--1.18 for the same models).

The two measurements thus point to the same explanation for the small photocentre orbit: the light-weighted
centre of the hot light lies near the centre of mass rather than at the WD. If the constant and the variable hot
light share a single lever arm, they can be combined (neglecting their weak correlation) to $\lambda = 0.98 \pm
0.20$, which is 3.1--4.0$\sigma$ below the WD value (2.2--3.1$\sigma$ to 3.3--4.2$\sigma$ for the alternative drift
models). What could place the hot light there? The nebular continuum and
much of the line emission arise in gas ionized by the hot component, which in symbiotic systems is often
associated with the giant's wind. These components contribute only 4 of the 21 per cent, however. Even if all of
them were centred on the giant, the blackbody continuum would need $\lambda \simeq 1.3$--1.4 to match, still below
the WD value. The $\simeq 9000$~K optically thick emitter, with a projected radius of $\simeq 3~\Rsun$, would then
itself have to be centred between the WD and the centre of mass, for example in an extended structure in the inner
binary. These estimates are indicative only, since the split
between the continuum and the nebular light depends on the adopted spectral models. A further caveat is that
equation~(\ref{eq:leverarm}) assumes that the giant's own light is centred on its centre of mass. A Roche-lobe-filling
giant is elongated towards the inner Lagrangian point, gravity-darkened near it and irradiated on its inner face.
All three effects displace its light centre along the line joining the stars, the first and last towards the WD
and the second away from it. For a giant radius of $\simeq 0.3$~AU, plausible net displacements of a few hundredths
of an AU would shift the size-based $\lambda$ by $\simeq 0.1$--0.3 in either direction. The response-based $\lambda$
is affected only to the extent that the displacement changes with the hot light, as it would for irradiation.

\section{Discussion}
\label{sec:discussion}

We have shown that \Gaia\ DR4 provides a direct measurement of the orbital inclination of T CrB, $i = 66.0 \pm
1.7^\circ$, together with a self-contained spectroscopic orbit and a detailed picture of the hot component's
contribution to the optical light. That said, several aspects of our analysis merit additional comments.

\textit{Is the inclination robust?} The main systematic uncertainty is the modelling of the astrometric systematics.
The chromatic shift is fixed by the XP spectra and confirmed within the transits, and it changes $i$ by less than
$1^\circ$. The field-of-view terms change $i$ by $\simeq 3^\circ$. Our injection tests show that ignoring such a
drift biases $i$ low at T CrB's orbit--scan geometry, and that the corrected model is unbiased. Other descriptions
of the drift -- polynomials of third to fifth order for the difference between the fields of view, or a separate
quadratic or quartic for each field -- give $i = 65.7$--$67.2^\circ$, and fixing $\lambda$ rather than fitting it
gives $65.4^\circ$. These changes are smaller than the statistical error, but we cannot exclude further systematics
at the $\simeq 1$--$2^\circ$ level.

\textit{The parallax and distance.} The orbit-fit parallax, $\varpi = 1.100 \pm 0.016$~mas ($d = 909 \pm 13$~pc),
differs significantly ($2.9\sigma$) from the DR4 catalogue value, because the catalogue's single-star solution
partly absorbs the orbit. This matters well beyond astrometry: the distance sets the luminosities of both
components, the giant's radius from its angular diameter, and hence the inputs to SED and ellipsoidal modelling
such as that of \citet{Hinkle2025}, who fixed the distance to the (also single-star) DR3 value. It also enters the
lever-arm argument of Section~\ref{sec:location} directly. For T CrB, and by extension for other bright symbiotic
binaries with orbits of a few hundred days, the catalogue parallax should be used with caution, and an orbital
solution is required for an unbiased distance.

\textit{Eclipses.} T CrB has never been seen to eclipse. In particular, the ultraviolet continuum, which comes
from the WD and the inner disc, shows no eclipses \citep{Selvelli1992}. Is our inclination consistent with this?
To find out, we computed the eclipse geometry for a Roche-lobe-filling giant, taking the WD mass implied by our
inclination for $\Mrg = 0.69$--$1.12~\Msun$ (mass ratios $q = \Mrg/\Mwd = 0.61$--0.79, separations
$a = 192$--$214~\Rsun$). The WD itself is eclipsed at conjunction only if $i \geq 70.2$--$71.5^\circ$, or
$70.7$--$72.7^\circ$ for a spherical giant of radius $63.5~\Rsun$ \citep{Hinkle2025}. This agrees with the
$\simeq 70^\circ$ limit of \citet{Stanishev2004}. Our inclination lies 2.4--3.1$\sigma$ below the limit and is
therefore consistent with the absence of ultraviolet eclipses.

The outer disc is a different matter. \citet{Munari2025} modelled the orbital light curve with a disc of radius
$\simeq 58~\Rsun$ and a bright hot spot on its rim. They argued that the hot spot is never eclipsed, which
requires $i \leq 61.5^\circ$. Our calculation reproduces this: parts of a $58~\Rsun$ rim are hidden for
$i > 61.8$--$62.5^\circ$. At our inclination, 5--10 per cent of such a disc's area is hidden at conjunction, and
the limit is $2.6\sigma$ below our value. A smaller disc removes the tension. For a disc radius of $40~\Rsun$,
no part of the rim is eclipsed below $i = 65.1$--$66.2^\circ$, and for $20~\Rsun$ none is eclipsed below
67.9--$69.2^\circ$. The disc radius is not directly measured, and it need not be the same in quiescence and in
the super-active state. Unfortunately, the DR4 XP spectra cannot test this. Four visits fall within 0.04 in phase
of the conjunction with the giant in front, and their hot-continuum fluxes are 0.67--0.82 times the median of the
surrounding epochs. However, visits near the opposite conjunction, where no eclipse is possible, show similar
deficits (0.60--0.88), so these dips most likely reflect intrinsic variability. Taken together, our inclination is
consistent with an uneclipsed WD and inner disc, but it implies grazing eclipses of the outer disc rim unless the
disc is smaller than $\simeq 40~\Rsun$.

\textit{Implications for the SN~Ia question.} Our results do not decide whether T CrB is an SN~Ia progenitor, but
they sharpen the question. A WD near the Chandrasekhar mass is possible only if the giant is relatively massive,
$\Mrg \simeq 1.05~\Msun$. This is higher than the dynamical estimate of \citet{Hinkle2025}, but not implausible
for an evolved giant in a post-mass-transfer binary. Conversely, if $\Mrg \simeq 0.7$--$0.9~\Msun$, the WD is
1.1--1.3~\Msun\ -- still massive enough to explain the short recurrence time, but far from the Chandrasekhar limit.
Whether the WD gains mass between eruptions \citep{Schaefer2025,Starrfield2025} is a separate question, which the
forthcoming eruption itself should help to settle.

\textit{Why did the pipeline miss it?} T CrB has no binary solution in DR3 or DR4, although its orbit is evident
in the epoch astrometry (Appendix~\ref{app:catalogue}). In DR3, the spectroscopic pipeline did not process it
because its RV template was too cool; why it was also missed in DR4 is not clear.

\textit{What DR5 will add.} \Gaia\ DR5 will be based on the full 10.5 years of observations, about twice the
baseline used here. This will roughly double the number of transits and, more importantly, separate the orbit from
slow systematic drifts such as the one between the fields of view much more cleanly. DR5 is also expected to
improve the colour calibration of the astrometry \citep{Hernandez2026}, which may remove that drift at source. Its
epoch spectra will cover the end of the super-active state and the 2023 dip, extending the range of hot-light
fractions that the response parameter $\lambda$ relies on. The statistical error on the inclination should then
approach $\simeq 1^\circ$.

\section{Summary}
\label{sec:conclusions}

We have used \Gaia\ DR4 epoch astrometry, radial velocities and low-resolution spectroscopy, together with archival
\textit{HST} spectra, to study the orbit and light distribution of the recurrent nova T CrB during its super-active
state. Our main results are as follows.
\begin{enumerate}
  \item The DR4 epoch RVs alone give $\Krg = 24.21 \pm 0.09$~\kms, in excellent agreement with eight decades of
        ground-based RVs.
  \item The epoch astrometry clearly reveals the photocentre orbit. Measuring it accurately requires modelling
        two systematic effects: a
        chromatic error, which the epoch XP spectra predict and the individual CCD observations confirm, and a slow
        along-scan drift between \Gaia's two fields of view. The joint fit gives
        $i = 66.0 \pm 1.7^\circ$ and $\alpha = 0.468 \pm 0.018$~mas. The DR4 catalogue contains no binary
        solution for T CrB, although the orbit is evident in its epoch astrometry. The drift is absent in bluer stars observed with the same scanning law, but present
        in a red control star, so other red sources with DR4 epoch astrometry may need the same correction.
  \item The zero-point-corrected parallax from the orbit fit is $\varpi = 1.100 \pm 0.016$~mas ($d = 909 \pm 13$~pc).
        This is significantly ($2.9\sigma$) smaller than the DR4 catalogue parallax, whose single-star solution
        partly absorbs the orbital motion of the photocentre.
  \item The 2175~\AA\ feature in \textit{HST}/STIS spectra gives $\ebv = 0.10 \pm 0.02$.
  \item Forward modelling of the epoch BP/RP spectra shows that the hot component contributed $21 \pm 2$ per cent of
        the $G$-band light, rising from $\simeq 13$ per cent (2014) to $\simeq 25$ per cent (2016). The optical hot
        continuum is well described by a $\simeq 9000$~K blackbody with a projected radius of $\simeq 3~\Rsun$; a
        steady, viscously heated disc would require an implausibly high accretion rate. The veiling of the epoch
        RVS spectra independently confirms the variable red-band hot light. The Ca\,\textsc{ii} triplet is filled
        in by emission.
  \item At the \Gaia\ inclination, $\Mwd = 1.37~\Msun$ requires $\Mrg \simeq 1.05~\Msun$. A $0.69~\Msun$ giant
        implies $\Mwd \simeq 1.13~\Msun$.
  \item The photocentre orbit is smaller than expected if all of the hot light came from the WD
        (2.2--3.1$\sigma$), and it responds less strongly than expected to the changing hot-light fraction
        (2.9--3.3$\sigma$, although this depends on the model of the field-of-view drift). These two largely
        independent measurements both place the light-weighted centre of the hot light well away from the WD;
        combined, they place it near the centre of mass.
\end{enumerate}

\section*{A note on how this paper was produced}
By any standard measure of author contributions, the first author of this paper should be Claude (Anthropic).
Almost all of the analysis presented here was carried out by Claude (Claude Opus 5.5, working through Claude
Code). This includes the retrieval of the data, the joint astrometric and spectroscopic modelling, the treatment of
the systematic effects, the forward modelling of the BP/RP and ultraviolet spectra, and all figures. Claude also
wrote almost all of the text. The human authors defined the scientific questions, steered the analysis and
reviewed the results. Since journal policy does not allow AI systems to be listed as authors, we acknowledge
this contribution here. The human authors nevertheless retain full responsibility for the content of this paper,
including any errors. We used Claude because it was the tool available to us; nothing in the discussion below is
specific to it, and the issues we raise apply to frontier AI models in general.

The human authors would like to acknowledge how fundamentally ambivalent they are about publishing a paper whose
analysis and write-up have been so heavily AI-driven. We are not alone in this.\footnote{For
example, Claude wrote the code and the first draft of \citet{Ransom2026}. The lead author of
the present paper and Ransom have described their experience with this kind of work in strikingly similar terms: CK has
referred to it as ``exhilarating, but scary''; Ransom has stated he is ``both in awe and a bit frightened''
(\url{https://www.cv.nrao.edu/~sransom/coherentsearch_oxford.html}).} On the one hand, it is exhilarating to harness and witness the combination
of technical competence, physical insight, data analysis skill, writing ability and sheer speed that a model like
Claude Opus 5.5 can bring to bear on a research project.\footnote{Readers can judge this for themselves: we release
the complete transcript of the sessions in which this paper was produced, together with a short account of how the
work went, written by Claude (see Data Availability).} We also believe that the topic of our paper is of
significant astrophysical interest, and we are as confident of the results presented as we are of those in any of
the papers we have written prior to the arrival of AI. Much of this confidence derives from the ability to carry out
sanity checks and tests for systematic effects with an ease and speed that is completely unprecedented. Given all
this, it would seem odd \emph{not} to publish.

On the other hand, it seems clear to us that this is not a
sustainable path for research progress -- if by this we mean progress in \emph{human} understanding
\citep[cf.][]{Hogg2026}. From conception to first complete draft, this project was completed in a few days -- and in parallel with
several other projects of comparable (or larger) scope that are now simply waiting to be written up. And the
main bottleneck was not Claude, but the human authors -- who need sleep, who read and understand frustratingly
slowly, and who are extremely inefficient at hitting the Enter key repeatedly (to give Claude the permission it
needs to get on with things). Even so, the human authors' questions prompted several of the most important checks in
this paper. [The preceding sentence was suggested and added by Claude.] 
What this means is that the volume of genuinely interesting and correct results that can now be produced vastly exceeds the ability of human researchers to digest them.

We believe our community needs to urgently consider and decide how to deal with this situation. One specific idea in this context
-- suggested by \citet{Pasquato2026} -- is to cap the number of papers a given author can publish per year. It is
obviously debatable whether this particular approach is desirable or sufficient. But it has the great benefit of
being concrete and -- at least in principle -- practicable. arXiv has already introduced a version of this,
limiting each submitter to two submissions per month.\footnote{\url{https://blog.arxiv.org/2026/10/01/updated-rate-limit-policy/}}
The cost of running these models may itself become a
limiting factor, which would only widen the gap between well-funded and less well-funded institutions.
We need more of these ideas, we need to discuss them, and we need to implement \emph{something}.

A key consideration in all of this must be the prospects of early-career researchers, both present and future. How
do we keep their training and development a priority? How do we stop them being hit hardest by \emph{both} caps on
research output \emph{and} competition with AI-accelerated research? And what should their training look like, when
much of what we were trained to do can now be done faster by AI?

\section*{Acknowledgements}
In accordance with the journal's policy, we disclose that the analysis, the analysis code, the figures and most of
the text of this paper were produced with Claude Opus 5.5 (Anthropic), used through the Claude Code
command-line tool, as described in the preceding section.

This work has made use of data from the European Space Agency (ESA) mission \Gaia\
(\url{https://www.cosmos.esa.int/gaia}), processed by the \Gaia\ Data Processing and Analysis Consortium (DPAC,
\url{https://www.cosmos.esa.int/web/gaia/dpac/consortium}). Funding for the DPAC has been provided by national
institutions, in particular the institutions participating in the \Gaia\ Multilateral Agreement. This work has made use of
the Python package \textsc{GaiaXPy}, developed and maintained by members of the \Gaia\ Data Processing and Analysis
Consortium (DPAC), and in particular, Coordination Unit 5 (CU5), and the Data Processing Centre located at the
Institute of Astronomy, Cambridge, UK (DPCI). This research is
based on observations made with the NASA/ESA \textit{Hubble Space Telescope}, obtained from the MAST data archive at
the Space Telescope Science Institute, which is operated by the Association of Universities for Research in
Astronomy, Inc., under NASA contract NAS 5-26555; these observations are associated with programme 16486. We
acknowledge with thanks the variable star observations from the AAVSO International Database contributed by
observers worldwide, in particular those with observer codes FJQ and PVA, who together provided almost two thirds
of the $B$, $V$ and $I$ measurements during the DR4 interval.

We thank Cordelia Dashwood Brown for comments on the manuscript.

CK, PG and YZ thank the UKRI Science \& Technology Facilities Council (STFC) for support. PG also acknowledges funding
from a Royal Society Senior Leverhulme Trust Fellowship (SRF\textbackslash R1\textbackslash 241074). PN is supported
by the Thai Government's Development and Promotion of Science and Technology Talents Project (DPST). S.S. acknowledges STFC funding ST/X001075/1.

\section*{Data Availability}
All \Gaia\ data used are public in DR4 \citep{GaiaDR4}, the \textit{HST} spectra are available from MAST, and the
AAVSO photometry is available from the AAVSO International Database. The analysis code, the DR4 data extracts
used here, the MCMC chains of the baseline fit and the derived tables are available at
\url{https://github.com/lazygun37/tcrb-gaia-dr4} (directory \texttt{tcrb\_paper}). The repository also contains
two records of how the paper was produced (directory \texttt{tcrb\_paper/transcript}). The first is the complete transcript of
the Claude Code sessions in which the analysis was carried out and the paper drafted. It is a single web page that
lists every prompt with a one-line summary of the response, which can be unfolded to show the full response. The
second is a short summary of how the work went, written by Claude.

\bibliographystyle{mnras}
\bibliography{refs}

\appendix
\section{T CrB in the \textit{Gaia} DR4 Catalogue}
\label{app:catalogue}
To check whether DR4 already contains an orbit for T CrB, we searched every product on the DR4 bulk-download
server for its source\_id. T CrB appears in 35 of the 107 products that are indexed by source\_id. These are the
main source table and its companions, the astrophysical-parameter tables, the mean XP and RVS spectra, the
variability tables and all of the epoch data that we use in this paper. It is absent from all 15 non-single-star
tables (including the variability-induced-mover table), from the spectroscopic-orbit tables, and from the orbit
tables of the Performance Verification products. We also found no mention of T CrB in the DR4 documentation or in
the DR4 papers published so far. Table~\ref{tab:catalogue} lists the most relevant catalogue values.

T CrB has no binary solution in DR3 either (\texttt{non\_single\_star} $= 0$), although its DR3 entry already
showed clear signs of binarity: RUWE $= 1.64$, an astrometric excess noise of 0.25~mas (significance 126), and
strongly variable RVS velocities (\texttt{rv\_chisq\_pvalue} $= 0$, peak-to-peak range 50~\kms). DR4 shows the
same signs (RUWE $= 1.85$, \texttt{rv\_chisq\_pvalue} $= 0$). The missing DR3 spectroscopic orbit is
explained by the input selection: the DR3 SB1 pipeline only processed stars whose RV template has
$T_{\rm eff} = 3875$--8125~K \citep{Gosset2025}, and the template used for T CrB had 3600~K. The DR3
astrometric-binary pipeline did process T CrB, which has RUWE $> 1.4$, but none of its solutions passed the
acceptance criteria \citep{Halbwachs2023}. DR4 drops the temperature cut and uses a new input selection for the
astrometric pipelines \citep{Arenou2026}, and the documentation does not allow us to identify the step at which
T CrB was rejected. Its RV variability was instead modelled by the long-period-variable pipeline.

Every entry in Table~\ref{tab:catalogue} comes from a pipeline that treats T CrB as a single star. The
astrometric solution is a single-star solution with RUWE $= 1.85$, and its parallax is biased by the orbit
(Section~\ref{sec:astroresults}). The closest the catalogue comes to the orbit is the long-period-variable model
of the epoch RVs. Its main term reproduces our $\Krg$ and $\gamma$, and its $\porb/2$ harmonic is the same signal as the
apparent eccentricity of the \Gaia\ RVs (Section~\ref{sec:rv}). The 114-d main term of the $G$-band model is the
ellipsoidal modulation. The spurious-signal diagnostics detect the photocentre orbit as a 226-d periodicity in the
epoch astrometry, but this is a diagnostic flag, not a solution. The mean RV in the main source table
($-14.5 \pm 2.2$~\kms) is far from the systemic velocity ($-28.2$~\kms) and should not be used. T CrB was one of
the training stars of the variability classifier (class SYST), whereas the emission-line classifier labels it a
T~Tauri star.

The single-star astrophysical parameters should be treated with particular caution, since the hot component
contributes $\simeq 21$ per cent of the $G$-band light (Section~\ref{sec:xp}) and fills in the Ca\,\textsc{ii}
triplet (Section~\ref{sec:veiling}). The XP-based solution has a negative extinction and a super-solar metallicity,
and the two FLAME solutions, which also adopt the catalogue parallax, give giant radii of $46$ and $69~\Rsun$ and
masses of 1.19 and $1.02~\Msun$. These masses happen to bracket the $\Mrg \simeq 1.1~\Msun$ needed for a
Chandrasekhar-mass WD at our inclination, but given these caveats we do not use them.

\begin{table*}
  \caption{Selected Gaia DR4 catalogue values for T CrB (source\_id 1220110705972528512). All of them come
  from pipelines that treat T CrB as a single star (or, for the variability models, as a single variable
  source); none accounts for the orbit or the hot component. The DR4 catalogue contains no binary solution
  for T CrB. Uncertainties are as published; for the astrophysical parameters, the quoted ranges are the
  16th--84th percentiles.}
  \label{tab:catalogue}
  \begin{tabular}{ll}
  \hline
  Quantity & Value \\
  \hline
  \multicolumn{2}{l}{\textit{\texttt{gaia\_source}}} \\
  \quad $G$, $G_{\rm BP} - G_{\rm RP}$ & 8.784, 2.307 \\
  \quad $\varpi$ [mas] & $1.118 \pm 0.019$ \\
  \quad parallax bias $Z$ [mas] & $-0.056$ \\
  \quad $\mu_{\alpha^*}$, $\mu_\delta$ [mas\,yr$^{-1}$] & $-4.444 \pm 0.005$, $12.070 \pm 0.010$ \\
  \quad RUWE; excess noise [mas] & 1.85; 0.24 \\
  \quad $\nu_{\rm eff}$ used in astrometry [$\mu$m$^{-1}$] & 1.3305 \\
  \quad \texttt{non\_single\_star} (\texttt{all\_source\_flags}) & 0 \\
  \quad RV [\kms] (\texttt{all\_source\_rvs}) & $-14.5 \pm 2.2$ \\
  \quad \texttt{phot\_variable\_best\_class} & SYST \\
  \multicolumn{2}{l}{\textit{\texttt{vari\_long\_period\_variable} (harmonic models)}} \\
  \quad RV: mean [\kms] & $-28.21 \pm 0.05$ \\
  \quad RV: main term $P$ [d], amplitude [\kms] & $227.68 \pm 0.38$, $23.87 \pm 0.09$ \\
  \quad RV: $P/2$ harmonic amplitude [\kms] & $0.68 \pm 0.06$ \\
  \quad RV: other terms $P$ [d] (amplitude [\kms]) & 136 (0.43), 433 (0.50), 216 (0.51) \\
  \quad $G$: main term $P$ [d], amplitude [mag] & 114.06, $0.122 \pm 0.005$ \\
  \multicolumn{2}{l}{\textit{\texttt{spurious\_signal} (diagnostics)}} \\
  \quad astrometry: circular-orbit period [d] & 226.0 ($\log_{10}$ FAP $= -31.6$; 173 obs.) \\
  \quad photometry: period [d] & 114.2 ($\log_{10}$ FAP $= -52.1$) \\
  \multicolumn{2}{l}{\textit{Classification}} \\
  \quad variability classifier (one-vs-rest) & SYST, $p = 0.92$ (training star) \\
  \quad emission-line class (ESP-ELS) & T Tauri ($p = 0.67$), dMe (0.22) \\
  \quad H$\alpha$ pseudo-EW (ESP-ELS) [nm] & $-1.41 \pm 0.08$ \\
  \multicolumn{2}{l}{\textit{Single-star astrophysical parameters}} \\
  \quad GSP-Phot: $T_{\rm eff}$ [K], $\log g$, [M/H] & 3685, 1.26, $+0.80$ \\
  \quad GSP-Phot: $A_0$ [mag], distance [pc] & $-0.10$, 810 \\
  \quad GSP-Spec (calibrated): $T_{\rm eff}$ [K], $\log g$, [M/H] & 3422, 1.15, $-0.04$ \\
  \quad FLAME (XP): $R$ [\Rsun], $L$ [L$_\odot$], $M$ [\Msun] & $46^{+7}_{-5}$, $351^{+94}_{-67}$, $1.19^{+0.05}_{-0.03}$ \\
  \quad FLAME (RVS): $R$ [\Rsun], $L$ [L$_\odot$], $M$ [\Msun] & $69^{+7}_{-6}$, $588^{+94}_{-73}$, $1.02^{+0.05}_{-0.03}$ \\
  \hline
  \end{tabular}
\end{table*}

\section{Tests of the Systematics Model}
\label{app:tests}
The field-of-view terms change the inclination of T CrB by $\simeq 3^\circ$ (Section~\ref{sec:systematics}), so we
tested them, together with the chromatic shift, in four ways. For speed, all of these tests use a linear version of
our model: at fixed period, the photocentre orbit, the five astrometric parameters and the field-of-view terms are all
linear parameters, and only a single noise floor is found iteratively. On T CrB, this fast model reproduces the
full joint fit ($i = 66.3^{+1.7}_{-1.9}$~deg against $66.0 \pm 1.7$~deg).

\textit{The chromatic error within the transits.} The slope of the CCD centroids against their colour factors measures
$\Delta\nu_{\rm eff}$ in each transit, independently of everything else in the model. For T CrB it gives
$+0.023 \pm 0.002~\mu$m$^{-1}$ on average and follows the XP prediction (Fig.~\ref{fig:systematics}a). For all five
control stars, whose colours did not change, it is consistent with zero (Table~\ref{tab:controls}), as it should be.
Once the field-of-view terms are included, the fixed chromatic shift improves T CrB's fit by $\Delta\chi^2 = 73$
without any free parameter. Adding a free chromatic term quadratic in time on top improves it by only
$\Delta\chi^2 = 9.4$ for three parameters ($p = 0.02$) and changes $i$ by $+1.3^\circ$.

\textit{Control stars.} We fitted the model to five stars with $G = 8.8$--9.6 at $0.2$--$0.4^\circ$ from
T CrB, which share its scanning law (Table~\ref{tab:controls}). Four of them, with $G_{\rm BP} - G_{\rm RP} =
0.5$--1.7, show no drift. The six field-of-view terms improve their fits by only $\Delta\chi^2 = 2.5$--7.8, and their
noise floors (0.020--0.034~mas) are unchanged. The fifth control is a variable M giant with
$G_{\rm BP} - G_{\rm RP} = 2.99$. It shows a drift in the same sense as T CrB's, with about a third of the amplitude
(rms 35 against 95~$\mu$as; $\Delta\chi^2 = 125$), and the field-of-view terms reduce its noise floor from 0.068 to 0.050~mas. Its chromatic
error within the transits, however, is zero. The drift is therefore an instrumental effect that appears to affect
very red sources, not a chromatic one. Importantly, the field-of-view terms do not create spurious orbits in any of
the controls: their fitted photocentre semi-major axes remain at 0.005--0.034~mas.

\textit{Injection and recovery.} Into the real abscissae of each control star, we injected T CrB's photocentre orbit
($\alpha = 0.468$~mas) at three inclinations, together with T CrB's fitted field-of-view terms multiplied by $k = 0$,
1 or 2. We then added Gaussian noise up to T CrB's noise floor and fitted the results with and without the
field-of-view terms. Table~\ref{tab:injection} summarizes the results. Without a drift ($k = 0$), both models recover
the inclination without significant bias, and the field-of-view terms cost little precision. With T CrB's drift
($k = 1$) and T CrB's orientation on the sky, the uncorrected model underestimates $i$ by 0.7--$1.0^\circ$ (and by
1.1--$1.4^\circ$ for $k = 2$). For random orientations, the bias averages out, but the scatter grows. In every case,
the corrected model recovers $i$ to within $0.3^\circ$, which is small compared with the statistical error.

\textit{Phase-locked chromatic terms.} Finally, we allowed $\Delta\nu_{\rm eff}$ to vary with orbital phase, in
addition to the XP prediction, as it might if colour changes around the orbit were not captured by our
decomposition. With the field-of-view terms included, harmonics 1 and 1--2 of the orbital phase improve the fit by
$\Delta\chi^2 = 1.6$ (2 parameters; $p = 0.46$) and 3.6 (4 parameters; $p = 0.46$), respectively, and they change
$i$ by only $+0.1^\circ$ and $+0.5^\circ$. Without the field-of-view terms, phase-locked terms are much less effective.
At the same noise floor (0.069~mas), they improve the fit by $\Delta\chi^2 = 115$ for four parameters, against 355
for the six field-of-view terms; with the noise floor fitted, they reduce it only to 0.113~mas, against 0.069~mas.
All quoted $p$ values are $\chi^2$ tail probabilities. The remaining systematic error is a slow drift, not a
phase-locked effect.

\begin{table*}
  \caption{Single-star control fits. Five stars of similar brightness within $0.4^\circ$ of T CrB, which
  share its scanning law, fitted with the fast linear version of our model (fixed period; orbit, five
  astrometric parameters and a noise floor), without and with the field-of-view terms (an along-scan offset for
  each field of view and a 4th-order drift of their difference, $\Delta(\tau)$). $\alpha$ is the (spurious)
  photocentre semi-major axis and $s$ the fitted noise floor; $\Delta\chi^2$ is the improvement from the six terms at
  fixed noise floor, and rms is the rms of the fitted field-of-view
  terms about their means over the transits. $\Delta\nu_{\rm eff}$ is the chromatic error measured within the transits, from
  the slope of the CCD centroids against \texttt{colour\_factor\_al} (independent of all fitted terms).
  $^a$ With its XP chromatic shift removed.}
  \label{tab:controls}
  \begin{tabular}{lcccccccccc}
  \hline
  Source & $G$ & $G_{\rm BP}-G_{\rm RP}$ & $N_{\rm tr}$ & \multicolumn{2}{c}{$\alpha$ [mas]} & \multicolumn{2}{c}{$s$ [mas]} & $\Delta\chi^2$ & rms & $\Delta\nu_{\rm eff}$ \\
  & & & & none & FoV & none & FoV & & [$\mu$as] & [$10^{-3}\,\mu$m$^{-1}$] \\
  \hline
  1220165715913685504 & 9.27 & 0.52 & 176 & 0.006 & 0.009 & 0.026 & 0.026 & 4.1 & 4 & $+0.9 \pm 1.5$ \\
  1220181383954410496 & 9.55 & 1.07 & 169 & 0.005 & 0.005 & 0.020 & 0.020 & 7.8 & 7 & $+1.1 \pm 1.6$ \\
  1220136063459384064 & 9.57 & 1.21 & 212 & 0.007 & 0.007 & 0.024 & 0.024 & 2.5 & 4 & $-1.1 \pm 1.3$ \\
  1220126992488452992 & 8.82 & 1.65 & 208 & 0.017 & 0.018 & 0.034 & 0.034 & 3.0 & 5 & $+2.1 \pm 1.6$ \\
  1220138880957883520 & 9.15 & 2.99 & 216 & 0.023 & 0.034 & 0.068 & 0.050 & 124.7 & 35 & $-1.6 \pm 1.4$ \\
  \hline
  T CrB$^a$ & 8.78 & 2.31 & 202 & 0.452 & 0.464 & 0.127 & 0.069 & 355 & 95 & $+22.7 \pm 1.6$ \\
  \hline
  \end{tabular}
\end{table*}

\begin{table*}
  \caption{Injection--recovery tests of the field-of-view terms. T CrB's orbit ($\alpha = 0.468$~mas)
  was injected at inclination $i_{\rm true}$ into the real abscissae of the five control stars, together with
  T CrB's fitted field-of-view terms multiplied by $k$, and Gaussian noise up to T CrB's noise floor. The
  node was either T CrB's ($\Omega = 357^\circ$, $\omega = 223^\circ$) or random. Each cell gives the median
  of $i_{\rm fit} - i_{\rm true}$ (degrees) over 500 realizations (100 per control star), with half the 16th--84th
  percentile range in parentheses, for fits without and with the field-of-view terms. The last two columns give the
  median bias in $\alpha$ (mas).}
  \label{tab:injection}
  \begin{tabular}{llccccccrr}
  \hline
  Node & $k$ & \multicolumn{3}{c}{no field-of-view terms} & \multicolumn{3}{c}{with field-of-view terms} & \multicolumn{2}{c}{$\Delta\alpha$ [mas]} \\
  & & $i_{\rm true} = 60^\circ$ & $65^\circ$ & $70^\circ$ & $60^\circ$ & $65^\circ$ & $70^\circ$ & none & FoV \\
  \hline
  T CrB & 0 & $-0.4$ (1.9) & $-0.4$ (1.6) & $-0.3$ (1.5) & $-0.3$ (1.9) & $-0.2$ (1.5) & $-0.1$ (1.6) & $-0.005$ & $-0.005$ \\
   & 1 & $-1.0$ (2.2) & $-0.9$ (1.9) & $-0.7$ (1.7) & $-0.3$ (1.9) & $-0.2$ (1.6) & $-0.1$ (1.6) & $-0.006$ & $-0.005$ \\
   & 2 & $-1.4$ (2.8) & $-1.1$ (2.3) & $-1.1$ (2.0) & $-0.3$ (2.0) & $-0.2$ (1.7) & $-0.1$ (1.4) & $-0.003$ & $-0.005$ \\
  \hline
  random & 0 & $+0.3$ (2.2) & $+0.1$ (2.1) & $+0.2$ (1.8) & $+0.3$ (2.4) & $+0.1$ (2.4) & $+0.2$ (2.0) & $-0.000$ & $+0.000$ \\
   & 1 & $+0.0$ (2.3) & $+0.0$ (2.1) & $+0.0$ (1.9) & $-0.1$ (2.4) & $+0.1$ (2.1) & $+0.1$ (2.3) & $+0.000$ & $+0.000$ \\
   & 2 & $+0.5$ (3.3) & $+0.0$ (3.1) & $+0.1$ (3.1) & $+0.3$ (2.3) & $+0.0$ (2.2) & $-0.0$ (2.0) & $+0.001$ & $+0.001$ \\
  \hline
  \end{tabular}
\end{table*}

\section{A control: EG And}
\label{app:control}
To test the complete pipeline on a system with known parameters, we applied it to EG And (\Gaia\ source\_id
369176289048301312, $G = 6.3$), a symbiotic binary consisting of an M giant and a WD. Like T CrB, it has a
near-circular orbit and a photocentre orbit of $\simeq 0.5$~mas. DR4 contains an astrometry-only orbit for it,
derived by the \Gaia\ pipeline independently of any RVs. Ground-based spectroscopic orbits have been published by
\citet{Fekel2000} and \citet{KenyonGarcia2016}. We used its DR4 epoch astrometry (68 transits) and 46 DR4 epoch RVS
velocities, and fitted them with exactly the code and model used for T CrB (Section~\ref{sec:astrometry}), with the
period fixed at its literature value. EG And's chromatic error within the transits is zero
($+0.0006 \pm 0.0024~\mu$m$^{-1}$), so we applied no chromatic shift. We also ran a fit with the period free. We used no hot-light scaling.

Table~\ref{tab:control} compares the results. Our photocentre semi-major axis, inclination, nodal angle and parallax
agree with the independent DR4 orbit to within $1.4\sigma$, and the RVs resolve its
$180^\circ$ ambiguity in $\Omega$. Our inclination, $74.3 \pm 2.7^\circ$, is consistent with the constraint
$i \gtrsim 70^\circ$ from ultraviolet eclipses of the WD by the giant's wind \citep{Shagatova2016}. At the literature
period, our epoch of conjunction agrees with the ephemeris of \citet{Fekel2000} to within 1~d. With the period free,
we obtain $480.4 \pm 1.2$~d, $1.8\sigma$ below the literature value, and the epoch shifts by 4~d ($1.5\sigma$). The systemic velocity differs by 0.7--1.0~\kms, a
typical zero-point difference. Our semi-amplitude, $K = 7.81 \pm 0.18$~\kms, is higher than the combined optical
solutions ($\simeq 7.3$~\kms) but agrees with those based on near-infrared spectra alone ($7.7 \pm 0.3$ and
$7.66 \pm 0.22$~\kms; \citealt{Fekel2000,KenyonGarcia2016}). Since the RVS spectra are also near-infrared, this
probably reflects a wavelength dependence of the measured RVs rather than a problem with our fit.

EG And requires per-transit noise floors (0.06 and 0.12~mas for the two fields of view) well above the formal errors,
as T CrB does. The field-of-view terms lower its inclination by $1.8^\circ$. The DR4 orbit quotes smaller
uncertainties than ours, mainly because it treats the CCD observations within a transit as independent and adds
only a small per-CCD jitter (0.031~mas), whereas the excess noise we find is common to all CCDs of a transit.

\begin{table*}
  \caption{Control analysis of EG And: our pipeline (baseline model with field-of-view terms,
  $P$ fixed unless stated) compared with the independent DR4 astrometry-only orbit and with published
  ground-based orbits. Our $\Omega$ is the ascending node (RV-resolved).
  $^a$ \citet{Fekel2000}. $^b$ \citet{KenyonGarcia2016}, all published RVs. $^c$ Conjunction with the giant in
  front; for the literature, their ephemerides propagated to the \Gaia\ epoch. $^d$ See \citet{Shagatova2016}
  and references therein. $^e$ An astrometry-only orbit determines $\Omega$ only modulo $180^\circ$.}
  \label{tab:control}
  \begin{tabular}{llll}
  \hline
  Quantity & This pipeline & DR4 orbit (astrometry only) & Literature \\
  \hline
  $\porb$ [d] & 482.57 (fixed); $480.4 \pm 1.2$ (free) & $482.4 \pm 1.8$ & $482.57 \pm 0.53$$^a$; $482.5 \pm 1.3$$^b$ \\
  $K$ [\kms] & $7.81 \pm 0.18$ & -- & $7.32 \pm 0.27$$^a$; $7.30 \pm 0.13$$^b$ \\
  \quad near-IR spectra only &  & -- & $7.7 \pm 0.3$$^a$; $7.66 \pm 0.22$$^b$ \\
  $\gamma$ [\kms] & $-95.69 \pm 0.13$ & -- & $-95.00 \pm 0.16$$^a$; $-94.74 \pm 0.09$$^b$ \\
  $T_{\rm conj}$ [BJD$-2450000$]$^c$ & $6957.8 \pm 1.6$ & -- & $6956.6 \pm 7.3$$^a$; $6963.1 \pm 18.2$$^b$ \\
  $\alpha$ [mas] & $0.562 \pm 0.027$ & $0.555 \pm 0.018$ & -- \\
  $i$ [deg] & $74.3 \pm 2.7$ & $69.8 \pm 1.7$ & $\gtrsim 70$ (UV eclipses)$^d$ \\
  $\Omega$ [deg] & $96.9 \pm 2.3$ & $99.8 \pm 2.0$$^e$ & -- \\
  $\varpi$ (uncorrected) [mas] & $1.627 \pm 0.022$ & $1.632 \pm 0.014$ & -- \\
  $e$ & 0 (fixed) & $0.05 \pm 0.05$ & 0 (adopted)$^{a,b}$ \\
  \hline
  \end{tabular}
\end{table*}

\bsp
\label{lastpage}
\end{document}